\documentclass[12pt,a4paper]{article}

\usepackage[a4paper, left=2.5cm, right=2.5cm,
            top=2.5cm, bottom=3.5cm,
            footskip=1.5cm]{geometry}
\usepackage[utf8]{inputenc}
\usepackage[T1]{fontenc}
\usepackage{comment}

\usepackage{amsmath}
\usepackage{amssymb}
\usepackage{amsthm}
\usepackage{thmtools}

\usepackage{graphicx}
\usepackage{placeins}

\usepackage{textcomp}
\usepackage{xcolor}
\usepackage{listings}

\usepackage[colorlinks=true, allcolors=blue]{hyperref}

\newtheorem{lemma}{Lemma}
\newtheorem{theorem}{Theorem}
\newtheorem{conjecture}{Conjecture}
\newtheorem{definition}{Definition}
\newtheorem{corollary}{Corollary}

\newcommand{\cert}[1]{\hyperref[app:castle_certificate]{\textup{\texttt{(#1)}}}}
\newcommand{\wcert}[1]{\hyperref[app:castle_certificate]{\textup{\texttt{#1}}}}

\begin{document}
\hypersetup{pageanchor=false}
\begin{titlepage}
\thispagestyle{empty}

\vskip5cm             

\begin{center} 
{\large {\bf Periodic Emergence and Persistence of Localized Patterns }}
\end{center}
\begin{center}
{\large {\bf in a Chaotic Meta-Fibonacci Sequence }}
\end{center}
\vskip0.5cm
\begin{center}
{\large Klaus Pinn}\\
\vskip5mm
{\sl Independent Researcher }\\
{Berlin, Germany \\
 e--mail: klaus.pinn@gmail.com
 }
\end{center}
\vskip0.5cm
\begin{abstract}
\par\noindent
We study the meta-Fibonacci recurrence $D(n)=D(D(n-1))+D(n-1-D(n-2))$, with $D(1)=D(2)=1$ (OEIS A055748). Like Hofstadter's $Q$ sequence,
$D$ exhibits highly irregular fluctuations. Strikingly regular patterns occur near the boundaries of the generations $[2^k,2^{k+1}]$.
Writing $n=2^k+m$, we define $d_k(m)=D(2^k+m)-2^{k-1}$.

Assuming only the dyadic conjecture $D(2^k)=D(2^k+1)=2^{k-1}$ for $k\geq2$, we give a computer-assisted proof that a fixed pattern of
49 consecutive entries recurs at different positions and vertical offsets in the reduced sequences $d_k$. A new copy (a ``castle'') emerges every
62 generations, starting at $k=24$, and all previously established castles persist.

For $k\geq24$, the first summand of the reduced recurrence vanishes on an initial interval $2\leq m\leq L_k$ and becomes positive at
$m=L_k+1$. On this interval each entry is copied from the preceding generation. We call this the single-legged recurrence.
A growing block of equal entries separates each castle from a 21-entry pattern to its left, the ``moat''. This configuration ensures persistence.
The dynamics of a finite interval moving with the castle produces the next castle after 62 generations. The finite checks use exact integer
arithmetic in a Fortran program included in the Appendix.

Under the same conjecture we determine $L_k$ exactly and show that $L_{k+62}=L_k+62k+1823$ for $k\geq24$. For $0\leq m\leq L_k$ with
$m/k^2\to x$ as $k\to\infty$, we prove that $x\in[0,1/2]$ and $d_k(m)/k\to1-\sqrt{1-2x}$.
\end{abstract}
\end{titlepage}
\hypersetup{pageanchor=true}
\setcounter{tocdepth}{2}
\begingroup
\linespread{0.90}\selectfont
\tableofcontents
\endgroup
\newpage 
\phantomsection
\addcontentsline{toc}{section}{List of mathematical statements}
\listoftheorems[title={List of mathematical statements}]
\newpage
\section*{Introduction} \label{sec:intro}
\addcontentsline{toc}{section}{Introduction}
Meta-Fibonacci sequences remain a challenging subject for mathematical study~\cite{Conolly,Guy}. There are ``well-behaved'' versions, such as Conway's
sequence
\begin{align*}
&a(1)=a(2)=1 \, , \\
&a(n)=a(a(n-1))+a(n-a(n-1))
\; \text{for} \; n>2 \, . 
\end{align*}
It behaves in a regular and completely predictable way~\cite{Kubo,Mallows}. Other meta-Fibonacci sequences with intricate yet regular
behavior have been studied successfully \cite{Fox,Tanny}. Powerful combinatorial techniques have been developed
for the analysis of such sequences, including representations in terms of labeled trees \cite{Isgur}.

In contrast, the famous Hofstadter sequence introduced in \cite{GEB},
\begin{align*}
&Q(1)=Q(2)=1 \, ,  \\
&Q(n)=Q(n-Q(n-1))+Q(n-Q(n-2)) 
\; \text{for} \; n>2 \, ,
\end{align*}
exhibits wild, apparently chaotic fluctuations. Despite considerable efforts, it remains unknown whether the recurrence defines $Q(n)$ for all positive
integers. For recent investigations related to this existence problem, see \cite{DeaneGentile1,DeaneGentile2}.
Nevertheless, numerical and theoretical investigations have revealed remarkable structural and statistical
properties, including an underlying generational organization \cite{dalton,mypaper1,mypaper3}.
Alkan et al.~\cite{Alkan} studied both a finite chaotic solution and
infinite solutions of related Hofstadter--Huber recurrences.

For the variant of the Hofstadter recurrence obtained by adding $(-1)^n$ to its right-hand side, Mantovanelli~\cite{Mantovanelli} proved by
computer-assisted induction that all terms are well defined. Cloitre~\cite{Cloitre} gave a largely combinatorial proof and showed
that the ratio of the $n$th term to $n$ tends to $1/2$.

The sequence
\begin{align}
&D(1)=D(2)=1 \, , \notag \\
&D(n)=D(D(n-1))+D(n-1-D(n-2))
\; \text{for} \; n>2 \, , \label{eq:original-recurrence}
\end{align}
was introduced and studied in \cite{mypaper2}. It was further investigated using continuous self-referential functional equations in \cite{mypaper3}.
It is listed as A055748 in the On-Line Encyclopedia of Integer Sequences (OEIS)~\cite{OEIS}.

\begin{figure}
\centering
\includegraphics[width=13cm]{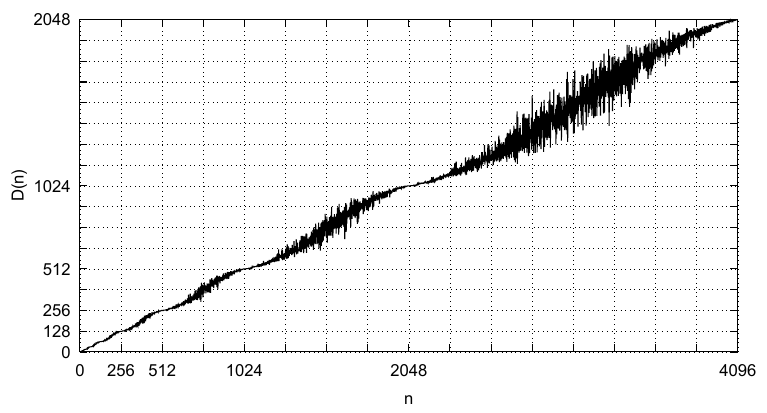}
\parbox[t]{0.85\textwidth}
{
\caption{\label{fig_D}
$D(n)$ for $n\leq 4096$.
The comparatively smooth neighborhoods of $n=2^k$ are clearly visible.
}}
\end{figure}

The apparent dyadic organization of $D(n)$ was first observed in \cite{mypaper2}. We call the indices $2^k\leq n\leq 2^{k+1}$ generation $k$, with adjacent
generations sharing one boundary point. While $D(n)$ exhibits large and irregular fluctuations in the bulk of each generation, the neighborhoods of
the generation boundaries display a much higher degree of regularity. Figure~\ref{fig_D} shows $D(n)$ for $n\leq 4096$.
In this paper, we focus on the highly structured behavior of the sequence immediately to the right of the dyadic generation boundaries. Our objective is to go beyond a phenomenological description and to establish rigorous mathematical results for selected structural features of this region.

Our starting point is the dyadic conjecture $D(2^k)=D(2^k+1)=2^{k-1}$ for $k\geq2$. We measure position and height relative to the beginning
of a generation by writing $n=2^k+m$ and $d_k(m)=D(2^k+m)-2^{k-1}$. A reduced recurrence for $d_k$ allows us to explore these neighborhoods
for very large generation numbers. Within them we identify a class of recurrent patterns, which we call castles.

The main result of this paper is a proof of the emergence and persistence of these structures across generations, conditional on the dyadic conjecture. 
The proof combines analytical arguments with a finite set of computer-assisted verifications performed in exact integer arithmetic.

The proof also determines the end of the initial interval on which the first summand of the reduced recurrence vanishes. On this interval each
entry is copied from the preceding generation. We call this the \emph{single-legged recurrence}. When $d_k(m)/k$ is plotted against $m/k^2$,
the generation profile exhibits a sequence of arcs. We derive the continuum limit of the first arc directly from the discrete structures, without
assuming smoothness of the limiting profile.

This paper is organized as follows. Section~\ref{sec:reduced} introduces the reduced sequences and the rolling algorithm. Section~\ref{sec:small} describes the small-$d$ regime on several scales. Section~\ref{sec:initial-plateaus} establishes the initial plateaus and the local recurrence framework. Section~\ref{sec:castles} introduces the castles and states the main theorem, proved in Section~\ref{sec:castle_proof}. Section~\ref{sec:domain1_results} derives the exact domain boundary and the first-arc continuum limit. Section~\ref{sec:discussion} discusses the role of the plateaus in the proof and outlines open questions. The Appendix contains the Fortran listings.

\section{Dyadic generations and the reduced recurrence} \label{sec:reduced}
\subsection{Two conjectures on \texorpdfstring{$D(n)$}{D(n)}}
The following two conjectures are motivated by observations reported in \cite{mypaper2}. 
\begin{conjecture}[Dyadic conjecture]\label{conj1}
Let $k \geq 2$. Then 
\begin{equation*}
D(2^k)=D(2^k+1) = 2^{k-1}  \, . 
\end{equation*}
\end{conjecture}

\noindent
The two summands in \eqref{eq:original-recurrence} evaluate $D$ at
$D(n-1)$ and $n-1-D(n-2)$, respectively. For $2^k<n\leq 2^{k+1}$,
we conjecture that both indices belong to generation $k-1$.
\begin{conjecture}[Generation locality]\label{conj2}
Let $k\geq 2$ and $n=2^k+m$ with $1\leq m\leq 2^k$. Then
\begin{align}
&2^{k-1} \leq D(n-1) \leq 2^{k}  \,  , \nonumber \\
&2^{k-1} \leq n-1-D(n-2) \leq 2^{k}  \, . \nonumber 
\end{align}
\end{conjecture}
\noindent 
Conjectures \ref{conj1} and \ref{conj2} have been verified up to and including $k=31$ and $k=30$, respectively, by direct iteration of the original recurrence. Both
computations involve more than two billion consecutive terms of the sequence $D(n)$. The corresponding Fortran programs are provided
in Appendix Sections \ref{lst:fortran-conj1} and \ref{lst:fortran-conj2}. Neither verification relies on the validity of the other conjecture.

The two conjectures play quite different roles in the present work. Conjecture~\ref{conj1} is the only conjecture on which our main theorem depends.
Conjecture~\ref{conj2} motivates the rolling algorithm introduced below. In the proofs of the Castle Theorem and its consequences, we verify
locality directly wherever it is needed.

\subsection{The reduced recurrence} \label{subsec:reduced_recurrence}

\begin{definition}[Reduced sequences]\label{def:reduced_recurrence}
For $k\geq 1$, we define the reduced sequences $d_k$ by
\[
D(2^k+m)=2^{k-1}+d_k(m) \, ,
\qquad m=0,1,\ldots,2^k \, .
\]
\end{definition}

\noindent
Note that adjacent generations overlap at their boundary points. For $k\geq 2$, we have
\[
2^{k-1}+d_k(0)
=2^{k-2}+d_{k-1}(2^{k-1})
=D(2^k) \, .
\]
In particular, Conjecture~\ref{conj1} implies
\[
d_k(2^k)=2^{k-1} \, , \qquad k\geq 1 \, .
\]

\begin{lemma}[Initial values and reduced recurrence]\label{lemma1}
The initial values of the reduced sequences are given by
\begin{align}\label{initial_conditions_k1}
&d_1(0)=0 \, , \notag \\
&d_1(1)=1 \, , \notag \\
&d_1(2)=1 \, ,
\end{align}
and, assuming Conjecture~\ref{conj1}, for $k\geq 2$,
\begin{align}\label{initial_conditions}
&d_k(0)=0 \, , \notag \\
&d_k(1)=0 \, .
\end{align}
If Conjecture~\ref{conj2} holds, the reduced sequences satisfy the recurrence \begin{equation}\label{eq:littled}
d_k(m)=d_{k-1}\bigl(d_k(m-1)\bigr)
+d_{k-1}\bigl(m-1-d_k(m-2)\bigr)
\end{equation}
for $k\geq 2$ and $2\leq m \leq 2^k$.
\end{lemma}

\begin{proof}
The initial values \eqref{initial_conditions_k1} follow directly from the original recurrence \eqref{eq:original-recurrence}, 
while \eqref{initial_conditions} follows from Conjecture~\ref{conj1}. For $n=2^k+m$, the two recursion arguments of the original recurrence can be written as 
\begin{align}
D(n-1)
&=2^{k-1}+d_k(m-1) \, , \notag \\
n-1-D(n-2)
&=2^{k-1}+m-1-d_k(m-2) \, . \notag
\end{align}
By Conjecture~\ref{conj2}, both arguments lie in the preceding generation. Applying Definition~\ref{def:reduced_recurrence} to the two terms on the right-hand side of the original
recurrence then yields
\begin{align}
2^{k-1}+d_k(m)
&=2^{k-2}+d_{k-1}\bigl(d_k(m-1)\bigr) \notag \\
&\quad +2^{k-2}
+d_{k-1}\bigl(m-1-d_k(m-2)\bigr) \, . \notag
\end{align}
Canceling the constant terms on both sides gives the reduced recurrence \eqref{eq:littled}.
\end{proof}

\noindent
For $k\geq2$ and $2\leq m\leq2^k$, we call the two indices
\[
 a_k(m)=d_k(m-1),\qquad b_k(m)=m-1-d_k(m-2)
\]
the \emph{first} and \emph{second recursion arguments} of \eqref{eq:littled}, 
respectively. Whenever both indices lie in $[0,2^{k-1}]$, they give positions in
generation $k-1$ measured from its left endpoint. The two
\emph{summands} are the values at these positions, so that
\[
 d_k(m)=\underbrace{d_{k-1}(a_k(m))}_{\text{first summand}}
        +\underbrace{d_{k-1}(b_k(m))}_{\text{second summand}}.
\]
Under Conjecture~\ref{conj1}, each reduced sequence with $k\geq2$ starts
with the pair $(0,0)$, whereas the original sequence starts with $(1,1)$.

Conjecture~\ref{conj2} guarantees the applicability of the reduced recurrence
throughout an entire generation. Locally, the derivation of \eqref{eq:littled}
requires only that both arguments lie in the domain of $d_{k-1}$, i.e.,
\begin{equation}\label{eq:locality_conditions}
 0\leq a_k(m)\leq2^{k-1},\qquad 0\leq b_k(m)\leq2^{k-1}.
\end{equation}
Conditions \eqref{eq:locality_conditions} can be checked explicitly in numerical computations or established analytically for particular
regions of the reduced sequences. Thus, Conjecture~\ref{conj2} need not be assumed
when working within such regions. This observation is essential for both the computational approach and the mathematical results presented below.

\subsection{The rolling algorithm}

The reduced recurrence \eqref{eq:littled} allows us to investigate the neighborhoods of the dyadic generation boundaries without computing the entire
sequence $D(n)$.

For a fixed maximum index $m_{\max}\geq 2$, we restrict the computation in each generation $k$ to the interval
\[
0\leq m\leq \mu_k \, , \qquad
\mu_k=\min(m_{\max},2^k) \, .
\]

Starting from the initial values of $d_1$ given in \eqref{initial_conditions_k1}, successive generations are computed using the initial conditions
\eqref{initial_conditions} and the reduced recurrence \eqref{eq:littled}.

The computation requires only two arrays, one for the preceding and one for the current generation. 
After each generation has been computed, the roles of the two arrays are interchanged. We refer to this computational scheme as the rolling algorithm.

Conjecture~\ref{conj2} places both recursion arguments $a_k(m)$ and
$b_k(m)$ in the full interval $[0,2^{k-1}]$. A truncated computation
requires both to lie in the smaller interval $[0,\mu_{k-1}]$.

Numerical investigations suggest that 
\begin{equation}\label{eq:reduced_bounds}
0\leq d_k(m)\leq m
\end{equation}
for all $k\geq2$ and $0\leq m\leq 2^k$. Applied at the two preceding
indices, this bound gives $0\leq a_k(m)\leq m-1$ and
$1\leq b_k(m)\leq m-1$ for $m\geq2$.
Together with Conjectures~\ref{conj1} and \ref{conj2}, this provides a sufficient condition
for the rolling algorithm to continue to arbitrarily large generation numbers for any fixed $m_{\max}$.

It is important to emphasize, however, that neither Conjecture~\ref{conj2} nor
\eqref{eq:reduced_bounds} needs to be assumed for the correctness of a completed computation.
At every step, the algorithm checks $a_k(m)$ and $b_k(m)$ against
the bounds of the computed segment of generation $k-1$ and terminates
if either check fails. Thus, the computed values are exact, conditional
only on Conjecture~\ref{conj1}.

An implementation of the rolling algorithm in Fortran is provided in Section~\ref{lst:rolling} of the Appendix.
The algorithm does not explicitly evaluate $2^k$. Instead, the upper limit of the computed segment
is doubled until $m_{\max}$ is reached.

The storage requirement of the algorithm is $O(m_{\max})$, and the number of recursion steps
required to reach generation $K$ is
$
O\left(\sum_{k=1}^{K}\mu_k\right)
=O(Km_{\max}) \, .
$
This is to be contrasted with the exponential storage and computational requirements of direct iteration of the original recurrence up to
generation $K$.

In particular, when studying regions whose extent grows quadratically with the generation number,
we may choose $m_{\max}=O(K^2)$. The resulting storage and computational requirements are then $O(K^2)$ and $O(K^3)$,
respectively. Here, storage requirements are measured in numbers of integer entries, and computational requirements
in numbers of arithmetic operations.
\section{The small-d regime} \label{sec:small}
The rolling algorithm described in the previous section allows us to explore the behavior of the reduced sequences \(d_k(m)\) over a wide 
range of generation numbers and length scales, revealing remarkable structures in the vicinity of the generation boundaries.
In the following, we proceed from large to progressively smaller scales, eventually reaching the scales at which the structures addressed by our rigorous results emerge.

We refer to the region near the beginning of each generation in which $d_k(m)$ remains comparatively small as the small-$d$ regime.

\subsection{From large to medium scales, self-similarity}
\begin{figure}
\centering
\includegraphics[width=13cm]{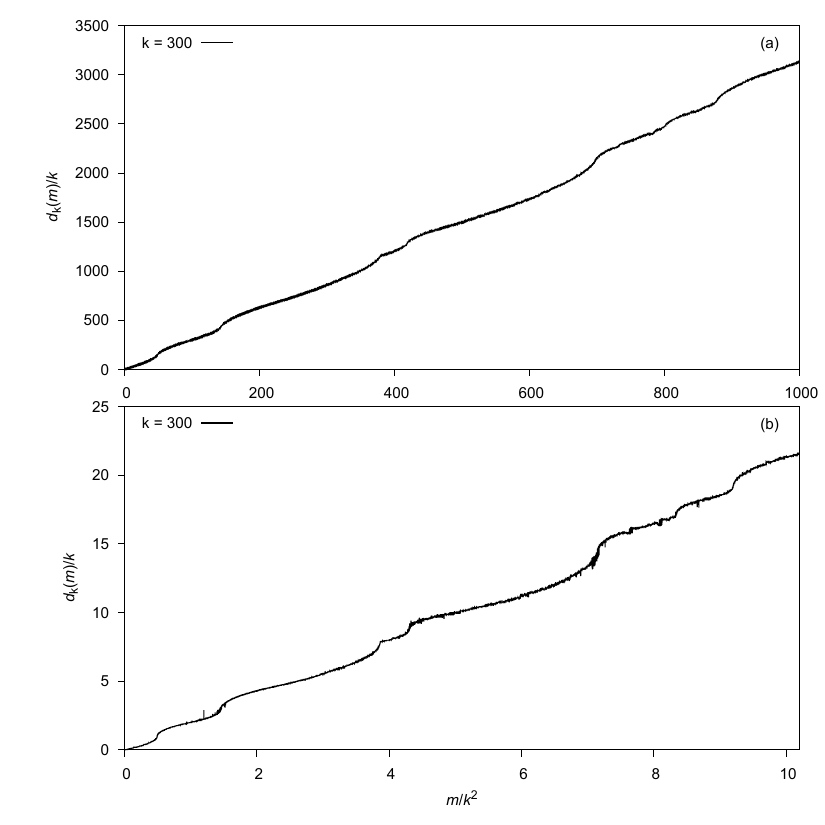}
\parbox[t]{0.85\textwidth}
{ \caption{\label{fig_selfsimilarity_k300}
The reduced sequence $d_k(m)$ for $k=300$, plotted in terms of the rescaled variables $x=m/k^2$ and $y=d_k(m)/k$. 
(a) Large-scale structure for $0\leq m\leq90{,}000{,}000$. (b) Magnification of the region $0\leq m\leq900{,}000$. The global arc-like structure of (b) is approximately 
reproduced on a horizontal scale 100 times larger.
} }
\end{figure}

We first consider the results for $k=300$ and $m_{\max}=1000 \, k^2$, shown in Fig.~\ref{fig_selfsimilarity_k300}. The data 
are plotted in terms of the rescaled variables $x=m/k^2$ and $y=d_k(m)/k$. The curves exhibit a characteristic pattern of connected 
arcs of alternating curvature. We observe two types of transitions between
successive arcs. The curvature may change sign (e.g., near $x=1/2$ in
panel (b)), or the arc structure may restart with an arc of positive
curvature similar to the initial one (e.g., near $x=4$).

A comparison of panels (a) and (b) suggests a remarkable degree of self-similarity within a single generation. 
The arc-like structure observed on the scale $x\lesssim10$ is approximately reproduced on a horizontal scale two orders of magnitude larger.

We shall not pursue this observation further in the present paper, but instead focus on structures and their dynamics on smaller scales, in particular in the region $x\lesssim1/2$.

\subsection{Medium scales, intergenerational scaling}
\begin{figure}
\centering
\includegraphics[width=13cm]{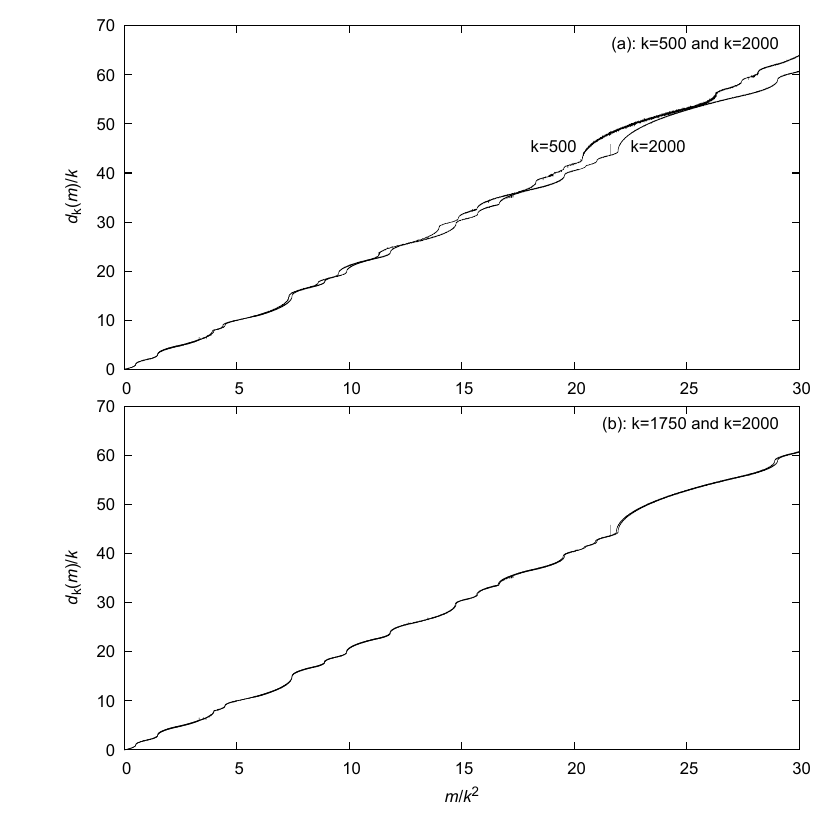}
\parbox[t]{0.85\textwidth}
{ \caption{\label{fig_scaling_xmax30}
Intergenerational scaling of the reduced sequences $d_k(m)$. (a) Comparison of generations $k=500$ and $k=2000$. 
(b) Comparison of generations $k=1750$ and $k=2000$. Note the increasing deviations at larger values of $x$ in (a) and the close agreement over the entire displayed interval in (b).
} }
\end{figure}

While Fig.~\ref{fig_selfsimilarity_k300} illustrates self-similarity within a single generation, we now compare the reduced 
sequences for different generation numbers $k$ in terms of the rescaled variables $x=m/k^2$ and $y=d_k(m)/k$.  Figure~\ref{fig_scaling_xmax30}(a) 
compares the results for $k=500$ and $k=2000$. The curves agree well at small values of $x$, while increasingly pronounced deviations are 
observed at larger values of $x$. For larger generation numbers, as illustrated in Fig.~\ref{fig_scaling_xmax30}(b), the agreement extends over a wider range of scales.

These observations suggest the existence of a continuum limit for $k \rightarrow \infty$, with an approach to the limiting curve that strongly depends on the scale under consideration.

\subsection{Small scales}
\begin{figure}
\centering
\includegraphics[width=13.7cm]{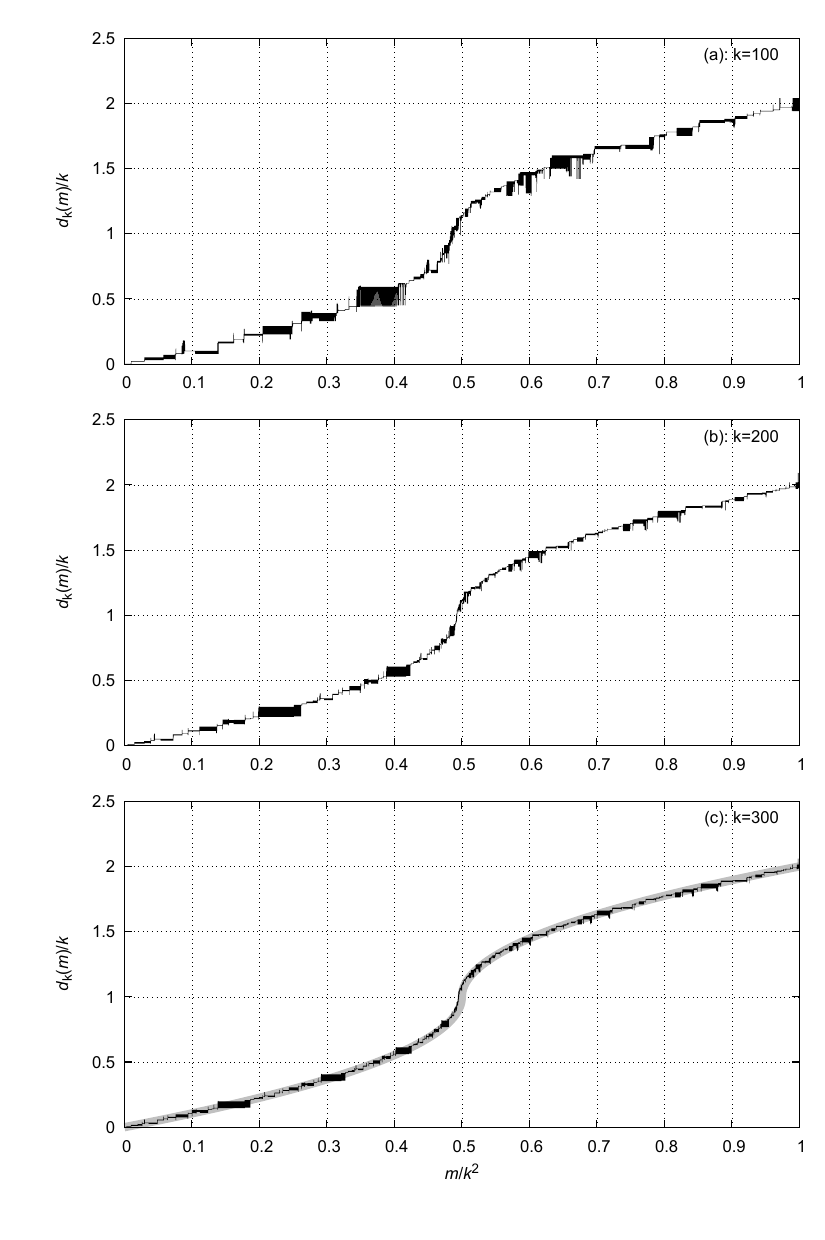}
\parbox[t]{0.85\textwidth}
{ \caption{\label{fig_domains1_and2}
The first two arcs of $d_k(m)/k$ versus $m/k^2$ for (a) $k=100$,
(b) $k=200$ and (c) $k=300$. Discrete structure persists as the profiles
become smoother. The grey curve in (c) shows the parameter-free
approximation \eqref{eq:continuum-first-two-arcs}.
} }
\end{figure}

Let us now turn to the structures observed for $x\leq1$. Results for $k=100,200,$ and $300$ are displayed in Fig.~\ref{fig_domains1_and2}. Two features are particularly noteworthy.
First, the curves exhibit a distinctly discrete fine structure. The fluctuations are apparently organized into locally regular patterns, such as blocks of 
oscillating values. Second, the overall shape appears to approach a universal curve with increasing generation number. The grey curve in 
Fig.~\ref{fig_domains1_and2}(c) represents a parameter-free two-arc approximation
derived formally in Section~\ref{subsec:formal_arcs}. We shall prove convergence
to its first branch in Section~\ref{subsec:continuum_rigorous} on the initial
interval of the single-legged recurrence (Domain~1, defined in
Section~\ref{subsec:domains}). The second branch remains a formal approximation.

\subsection{A first glimpse of propagating patterns}

\begin{figure}
\centering
\includegraphics[width=14cm]{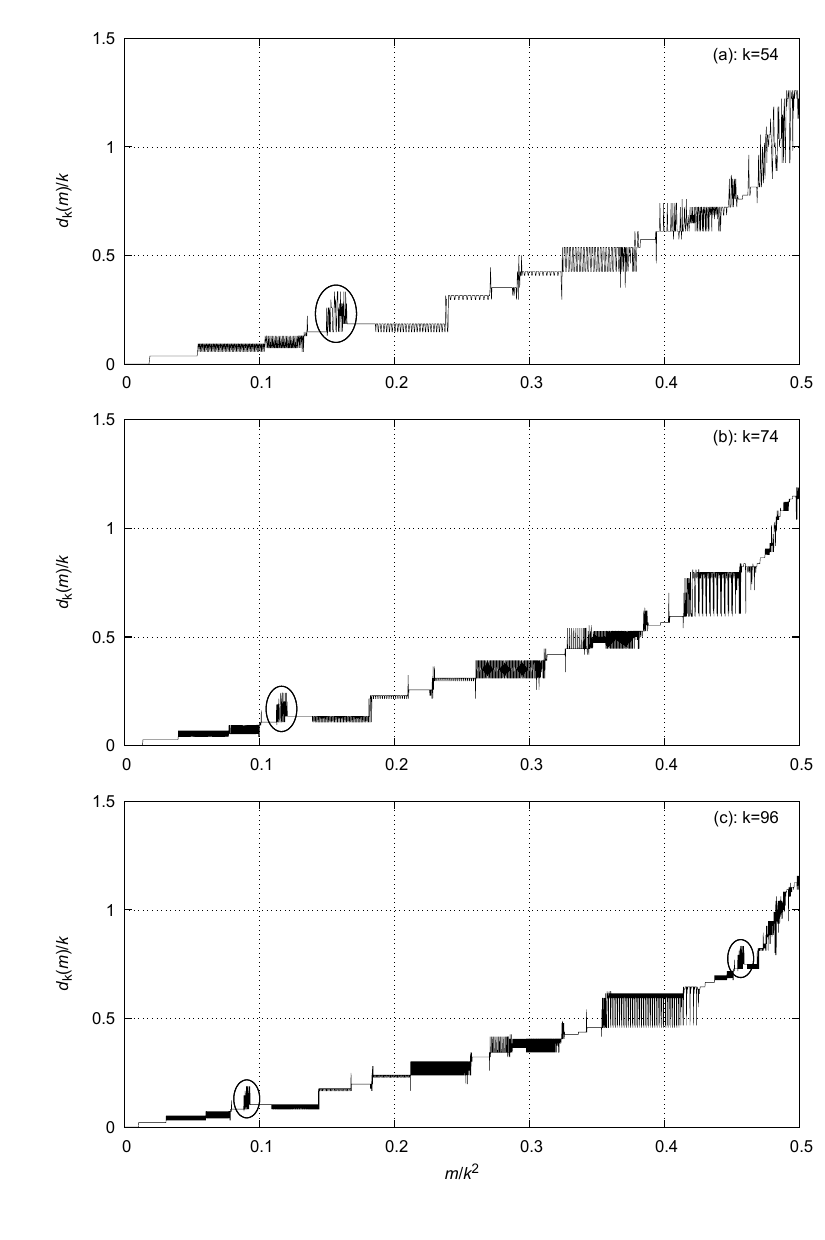}
\parbox[t]{0.85\textwidth}
{ \caption{\label{fig:first_castle_glimpse}
The ellipses mark castles in plots of $d_k(m)/k$ against $x=m/k^2$
($x\leq0.5$) for (a) $k=54$, (b) $k=74$ and (c) $k=96$. The first
castle moves to smaller $x$ as $k$ increases. A second castle is visible
in (c).
} }
\end{figure}

The small-scale plots of Fig.~\ref{fig_domains1_and2} already suggest that the small-$d$ regime contains more than a smooth limiting profile with superimposed discrete
fluctuations. Upon further magnification, one observes localized patterns that stand out from their surroundings by a characteristic internal
structure. Figure~\ref{fig:first_castle_glimpse} shows an example.

These observations point to the main theme of the present paper. Our goal is not merely to describe the small-$d$ regime phenomenologically, but to
identify a class of propagating local patterns and to prove rigorously their emergence and persistence across infinitely many generations.
One particularly important example, highlighted in Fig.~\ref{fig:first_castle_glimpse}, will later be formalized under the
name \emph{castle}.

Before turning to the precise definition and generational organization of these patterns, we develop in the next section the technical framework
required for their analysis. This includes the universal initial plateaus, a locally simplified form of the reduced recurrence, and a lemma for establishing
its validity on specified intervals.

\FloatBarrier

\section{Initial plateaus and the single-legged recurrence}\label{sec:initial-plateaus}

In this section we develop the local framework needed for the rigorous analysis of propagating patterns in the small-$d$ regime.
We begin by establishing the universal initial plateaus of the reduced sequences and derive the resulting simplifications of the recurrence.
We also discuss their implications for the observed large-scale shape of the first two arcs. Finally, we establish a local verification
lemma that will play an essential role in the proof of the Castle Theorem stated in Section~\ref{subsec:castle_theorem}. Throughout this section we assume Conjecture~\ref{conj1}.
Conjecture~\ref{conj2} is not required.

\subsection{The initial plateaus}

\begin{lemma}[Initial plateaus]
\label{lem:initial-plateaus}
Assume Conjecture~\ref{conj1}. Then, for every $k\geq 3$,
\begin{equation*}
  d_k(m)=
  \begin{cases}
    0, & 0\leq m<k,\\ 
    1, & m=k,\\  
    2, & k+1\leq m\leq 3k-5. 
  \end{cases}
\end{equation*}
\end{lemma}

\begin{proof}
For $k=3$, direct computation from the original recurrence gives
\[
(d_3(0),\ldots,d_3(4))=(0,0,0,1,2).
\]
Assume that the assertion holds for generation $k-1$, where $k\geq 4$. We use the reduced recurrence of Section~\ref{subsec:reduced_recurrence}, checking its local
applicability at each step.

Starting from $d_k(0)=d_k(1)=0$, induction on $m$, for $2\leq m<k$, gives
\[
  d_k(m)=d_{k-1}(0)+d_{k-1}(m-1)=0.
\]
Consequently,
\[
  d_k(k)=d_{k-1}(0)+d_{k-1}(k-1)=1.
\]
In both cases the recursion arguments $a_k(m)$ and $b_k(m)$ belong to $[0,k-1]$.

For $k+1\leq m\leq 3k-5$, proceed again by induction on $m$.
The first argument $a_k(m)=d_k(m-1)$ belongs to $\{1,2\}$, which lies
in the zero plateau of $d_{k-1}$ by the induction hypothesis. Hence
the first summand $d_{k-1}(a_k(m))$ vanishes. For the second argument we obtain
\[
  b_k(m)=m-1-d_k(m-2)=
  \begin{cases}
    k,   & m=k+1\text{ or }m=k+2,\\
    m-3, & m\geq k+3.
  \end{cases}
\]
Within the range of $m$ under consideration, $b_k(m)$ belongs to
$[k,3k-8]$. By the induction hypothesis, $d_{k-1}$ equals 2 throughout
this interval, and hence $d_k(m)=2$.

All recursion arguments used in this proof lie in the domain
$[0,2^{k-1}]$ of $d_{k-1}$, since $3k-8\leq 2^{k-1}$ for $k\geq 4$.
Also, $3k-5\leq 2^k$. Thus, all applications of the reduced recurrence
are justified without invoking Conjecture~\ref{conj2}.
\end{proof}

The zero plateau and the subsequent unit entry in Lemma~\ref{lem:initial-plateaus} establish the head pattern (C1) of the original paper \cite{mypaper2}, conditional on Conjecture~\ref{conj1} (the original generation numbered $k+1$ starts at $2^k+1$). The dyadic conjecture specifies boundary values included in the head and tail patterns C1 and C2 of that paper. In his study of a regular variant with initial values $1,2,1$, Cloitre~\cite[Section~8]{CloitreRegular} reports a constant zone of the original $D$ sequence on both sides of $2^k$ for $5\leq k\leq29$. Lemma~\ref{lem:initial-plateaus} proves the part $D(2^k+j)=2^{k-1}$ for $0\leq j<k$, under Conjecture~\ref{conj1}; the corresponding left-side assertion is not proved here.

\subsection{The single-legged recurrence and the first two domains}\label{subsec:domains}
Recall the recursion arguments $a_k(m)$ and $b_k(m)$ introduced in
Section~\ref{subsec:reduced_recurrence}. Whenever $a_k(m)$ lies in
the domain of $d_{k-1}$, we denote the first summand by
\[
 \sigma_k(m)=d_{k-1}(a_k(m)).
\]
If $b_k(m)$ also lies in this domain, \eqref{eq:littled} reads
\[
 d_k(m)=\sigma_k(m)+d_{k-1}(b_k(m)).
\]

The two arguments play quite different roles in the small-$d$ regime.
For $m=O(k^2)$ with $d_k(m-1)=O(k)$ and $d_k(m-2)=O(k)$, the first argument
$a_k(m)$ is $O(k)$, while the second argument $b_k(m)$ differs from $m$
by $O(k)$. Thus the first summand $\sigma_k(m)$ samples the neighborhood
of the origin of generation $k-1$. The second summand copies an entry from
the vicinity of $m$ in that generation. Both the displacement of the copied
entry and the additive correction $\sigma_k(m)$ depend on values already
computed in generation $k$.

By Lemma~\ref{lem:initial-plateaus}, for $k\geq 4$ and
$0\leq a_k(m)\leq 3k-8$, the first summand $\sigma_k(m)$ is given explicitly by
\begin{equation}
  \sigma_k(m)=H_k(a_k(m)),\qquad
  H_k(z)=
  \begin{cases}
    0, & 0\leq z\leq k-2,\\
    1, & z=k-1,\\
    2, & k\leq z\leq 3k-8.
  \end{cases}
  \label{eq:plateau-function}
\end{equation}
As long as $b_k(m)$ belongs to the domain of $d_{k-1}$, we therefore have
\begin{equation}
  d_k(m)=H_k(d_k(m-1))
             +d_{k-1}(m-1-d_k(m-2)).
  \label{eq:plateau-recurrence}
\end{equation}
In \eqref{eq:plateau-recurrence} only the second summand must be retrieved
from the preceding generation. The explicit plateau function $H_k$ supplies
the first. For $0\leq a_k(m)\leq k-2$, we have $\sigma_k(m)=0$ and obtain
\begin{equation}
  d_k(m)=d_{k-1}(m-1-d_k(m-2)).
  \label{eq:single-legged}
\end{equation}
We call \eqref{eq:single-legged} the \emph{single-legged recurrence}.
Here the entry at position $m$ is copied from position $b_k(m)$ in
generation $k-1$. We call $b_k(m)$ the \emph{parent position} of $m$.
More generally, we use this term for the source of the second summand,
even when the first summand adds a correction.
For $k\leq a_k(m)\leq 3k-8$, the first summand equals 2 and
\eqref{eq:plateau-recurrence} becomes
\begin{equation}
  d_k(m)=2+d_{k-1}(m-1-d_k(m-2)).
  \label{eq:single-legged-plus-two}
\end{equation}

Suppose that, starting at $m=2$, the reduced recurrence is locally valid
and $\sigma_k(m)$ is nonnegative up to and including its first positive
value. We define \emph{Domain~1} to be the interval $2\leq m\leq L_k$,
where
\[
 L_k=\min\{m\geq2:\sigma_k(m)>0\}-1.
\]
Throughout Domain~1 the first summand $\sigma_k(m)$ vanishes and
\eqref{eq:single-legged} applies. Section~\ref{subsec:domain1_boundary} establishes the existence
of this first crossing and determines $L_k$ exactly for $k\geq24$.

To describe the next domain, suppose in addition that local validity and
nonnegativity of $\sigma_k(m)$ extend through the first value greater
than 2. Define
\begin{align*}
 M_k&=\min\{m\geq2:\sigma_k(m)>2\}-1,\\
 N_k&=1+\max\{m\in[2,M_k]:\sigma_k(m)\neq2\}.
\end{align*}
All indices in these sets are integers. When $N_k\leq M_k$, the two
intervals following Domain~1 are
\begin{align*}
 L_k+1\leq m\leq N_k-1 &\quad\text{(transition region)},\\
 N_k\leq m\leq M_k &\quad\text{(Domain 2)}.
\end{align*}
In the transition region the first summand $\sigma_k(m)$ can take values
in $\{0,1,2\}$. In Domain~2 it is identically 2, so that
\eqref{eq:single-legged-plus-two} applies. The two domains together with
their transition region constitute the \emph{semi-tame region}.

Numerically, the two domains correspond approximately to the first two
arcs in Fig.~\ref{fig_domains1_and2}. Their boundaries are defined by the
values of the first summand $\sigma_k(m)$, independently of the shape
of the curves. The plateau conditions in \eqref{eq:plateau-function}
are sufficient to establish these values locally.

\subsection{A formal continuum approximation}\label{subsec:formal_arcs}

The two simplified recurrences \eqref{eq:single-legged} and \eqref{eq:single-legged-plus-two} help explain the approximate shape of the first two arcs. To see this, we employ the
scaling variables introduced in Section~\ref{sec:small} and make the formal ansatz 
\begin{equation*}
  d_k(m)\simeq kF(x),\qquad x=\frac{m}{k^2}.
\end{equation*}
Away from the transition region, we replace $\sigma_k(m)$ by a constant $\sigma\in\{0,2\}$. Assuming sufficient smoothness of the scaling profile,
we approximate $d_k(m-2)$ by $kF(x)$ and obtain
\begin{align*}
  kF(x)&\simeq \sigma+(k-1)F\!\left(
          \frac{m-1-d_k(m-2)}{(k-1)^2}\right),\\
  \frac{m-1-d_k(m-2)}{(k-1)^2}
      &\simeq x+\frac{2x-F(x)}{k}+O(k^{-2}).
\end{align*}
Taylor expanding \(F\) to first order in \(1/k\) and canceling the leading terms of order \(k\), we obtain the differential equation
\begin{equation}
  (2x-F(x))F'(x)=F(x)-\sigma.
  \label{eq:continuum-ode}
\end{equation}
This expansion neglects the discrete fluctuations and possible finite-$k$ corrections to the scaling ansatz. In particular, convergence of \(d_k(m)/k\) alone would not justify retaining the first-order terms in \(1/k\) in the normalized recurrence.

On an increasing branch we may regard $x$ as a function of $F$. \eqref{eq:continuum-ode} then reads
\[
  (F-\sigma)\frac{dx}{dF}=2x-F,
\]
with the general solution
\begin{equation*}
  x=F-\frac{\sigma}{2}+C(F-\sigma)^2,
\end{equation*}
where $C$ is an integration constant, potentially different for the two branches.

The change from $\sigma=0$ to $\sigma=2$ is expected to occur near $F=1$, corresponding to the transition between the plateaus at levels 0 and 2 of
$d_{k-1}$. Motivated by the increasingly steep slope in the transition region of Fig.~\ref{fig_domains1_and2}, we select the solution with a vertical tangent at
$F=1$ and match the two branches continuously there. For $\sigma=0$, the condition $dx/dF=0$ at $F=1$ gives $C=-1/2$, and the matching point is
$x=1/2$. For $\sigma=2$, the condition $x=1/2$ at $F=1$ gives $C=1/2$.
The two increasing branches are consequently given by
\begin{equation}
  F(x)=
  \begin{cases}
    1-\sqrt{1-2x}, & 0\leq x\leq 1/2,\\[1mm]
    1+\sqrt{2x-1}, & 1/2\leq x\leq 1.
  \end{cases}
  \label{eq:continuum-first-two-arcs}
\end{equation}
This is the parameter-free approximation displayed in Fig.~\ref{fig_domains1_and2}(c). It describes the change from an arc of positive curvature to one of
negative curvature and is consistent with the observed scaled locations $x\simeq 1/2$ and $x\simeq 1$ for the end of the first and second arcs, respectively. The formal derivation does not establish convergence or the matching condition. The first branch will be proved independently in Section~\ref{sec:domain1_results}; no corresponding result is claimed here for the second branch. The approximation is not used in the proof of the Castle Theorem.

\subsection{Local verification of the reduced recurrence}

For the proof of the Castle Theorem, we do not need to determine the full extent of Domain~1 or Domain~2.
Instead, the validity of the reduced recurrence on a specified interval can be established a posteriori by
checking suitable conditions on a candidate sequence generated by the recurrence itself. The following lemma makes this observation precise.

\begin{lemma}[Local verification of the reduced recurrence]
\label{lem:local_verification}
Assume Conjecture~\ref{conj1}.
Let $k\geq 4$, let $2\leq p\leq q\leq 2^k$, and suppose
that the values of $d_{k-1}$ are known on a set
$I\subseteq\{0,\ldots,2^{k-1}\}$.
Let $s(m)$, $p-2\leq m\leq q$, be an integer-valued
candidate sequence with
\[
    s(p-2)=d_k(p-2), \qquad
    s(p-1)=d_k(p-1).
\]
Suppose that, for every $m=p,\ldots,q$,
\begin{equation}
\label{eq:local_verification}
\begin{aligned}
    &0 \leq s(m-1)\leq 3k-8,\\
    &m-1-s(m-2)\in I,\\
    &s(m)=H_k(s(m-1))
          +d_{k-1}(m-1-s(m-2)).
\end{aligned}
\end{equation}
Then
\[
    s(m)=d_k(m), \qquad p\leq m\leq q.
\]
\end{lemma}

\begin{proof}
We proceed by induction on $m$, starting from the two prescribed values. Suppose that $s(m-2)=d_k(m-2)$ and $s(m-1)=d_k(m-1)$.
The recursion arguments therefore agree with the candidate arguments,
\[
 a_k(m)=s(m-1),\qquad b_k(m)=m-1-s(m-2).
\]
By \eqref{eq:local_verification}, $a_k(m)$ lies in the plateau range
$[0,3k-8]$ covered by Lemma~\ref{lem:initial-plateaus}, while $b_k(m)$
belongs to the known set $I$. Both are in the domain of $d_{k-1}$,
so the locally valid reduced recurrence yields
\[
\begin{aligned}
    d_k(m)
    &=H_k(s(m-1))+d_{k-1}(m-1-s(m-2))\\
    &=s(m).
\end{aligned}
\]
This completes the induction.
\end{proof}
If the stronger bound $s(m-1)\leq k-2$ is satisfied throughout, the first summand $\sigma_k(m)$ vanishes identically,
and only the single-legged recurrence is needed.  The lemma separates two tasks: establishing the two
starting values in the current generation and verifying the conditions for local validity along the candidate
sequence. In particular, no prior knowledge of the actual values of $d_k$ on the interval $p\leq m\leq q$ or of the
location of the domain boundaries is required. Nor does the lemma rely on Conjecture~\ref{conj2}.

We shall use this lemma in the proof of the Castle Theorem.
The next section introduces the patterns whose emergence and persistence we shall prove.


\section{Castles and the main theorem}\label{sec:castles}

\subsection{The castle profile}

The phenomenological observations presented in Section~\ref{sec:small} suggest that the discrete fine structure of the small-$d$
regime contains patterns that are preserved under the transition from one generation to the next.

A particularly striking example is the structure highlighted in Fig.~\ref{fig:first_castle_glimpse}. Upon closer inspection, it turns out that the
same pattern occurs in many successive generations, changing its horizontal position but preserving its
internal structure exactly. Moreover, further copies of the pattern emerge at higher generation numbers, with
different vertical offsets.

\begin{figure}
\centering
\includegraphics[width=13cm]{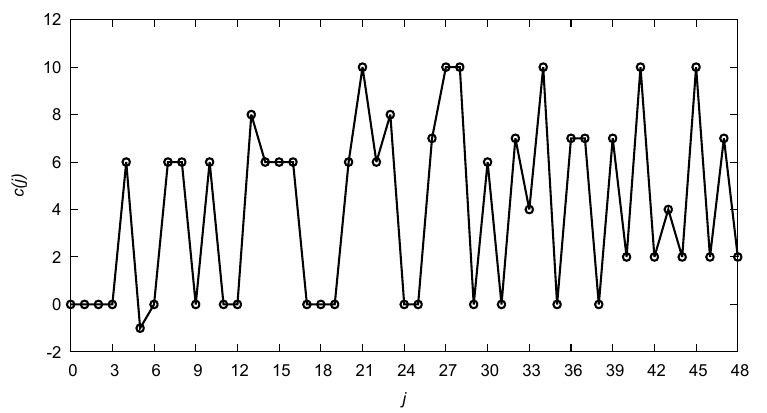}
\parbox[t]{0.85\textwidth}
 { \caption{\label{fig:castle_profile}
The castle profile $c(j)$.
 } }
\end{figure}

We refer to these structures as \emph{castles}. Their common profile is described by an integer-valued function
\[
    c:\{0,\ldots,48\}\longrightarrow\mathbb{Z},
\]
whose values are given in Table~\ref{tab:castle_profile} and displayed in Fig.~\ref{fig:castle_profile}.

An occurrence of the castle profile in generation $k$ at position $p$ and with base level $B$ is thus specified
by the relation
\begin{equation*}
    d_k(p+j)=B+c(j),
    \qquad 0\leq j\leq 48.
\end{equation*}

The term base level refers to the vertical offset of the profile, rather than to its minimum value. In fact,
\[
    \min_j c(j)=-1,
    \qquad
    \max_j c(j)=10.
\]
Every such occurrence consists of 49 consecutive entries of the reduced sequence.

\begin{table}[htbp]
\centering\small
\setlength{\tabcolsep}{4pt}
\begin{tabular}{rrr|rrr|rrr|rrr|rrr}
\hline
$j$ & $f(j)$ & $c(j)$ & $j$ & $f(j)$ & $c(j)$ & $j$ & $f(j)$ & $c(j)$ & $j$ & $f(j)$ & $c(j)$ & $j$ & $f(j)$ & $c(j)$ \\
\hline
0 & 0 & 0 & 10 & 4 & 6 & 20 & 20 & 6 & 30 & 20 & 6 & 40 & 40 & 2 \\
1 & 1 & 0 & 11 & 11 & 0 & 21 & 21 & 10 & 31 & 31 & 0 & 41 & 34 & 10 \\
2 & 2 & 0 & 12 & 6 & 0 & 22 & 16 & 6 & 32 & 26 & 7 & 42 & 40 & 2 \\
3 & 3 & 0 & 13 & 13 & 8 & 23 & 13 & 8 & 33 & 33 & 4 & 43 & 33 & 4 \\
4 & 4 & 6 & 14 & 14 & 6 & 24 & 18 & 0 & 34 & 27 & 10 & 44 & 42 & 2 \\
5 & 5 & -1 & 15 & 7 & 6 & 25 & 17 & 0 & 35 & 31 & 0 & 45 & 41 & 10 \\
6 & 0 & 0 & 16 & 10 & 6 & 26 & 26 & 7 & 36 & 26 & 7 & 46 & 44 & 2 \\
7 & 8 & 6 & 17 & 11 & 0 & 27 & 27 & 10 & 37 & 37 & 7 & 47 & 37 & 7 \\
8 & 8 & 6 & 18 & 12 & 0 & 28 & 21 & 10 & 38 & 31 & 0 & 48 & 46 & 2 \\
9 & 3 & 0 & 19 & 19 & 0 & 29 & 19 & 0 & 39 & 32 & 7 & 49 & 42 & 2 \\
\hline
\end{tabular}
\parbox[t]{0.85\textwidth}{
\caption{\label{tab:castle_profile}The castle profile $c(j)$ and the parent
position $f(j)=j-c(j-2)$ in coordinates moving with the castle, with
$c(-2)=c(-1)=0$. The fixed-point property $c(f(j))=c(j)$ can be checked
directly. Section~\ref{subsec:castle_fixed_point} explains its role in
the propagation of the profile. The additional entry $j=49$ immediately
follows the 49-entry castle.}}
\end{table}

Numerically, the first fully developed castle of the family studied here is found in generation $k=24$, at position $p=163$ and with base level $B=8$.

The remarkable property of this structure is not merely its persistence across generations. As we shall see, the dynamics of the reduced sequences gives rise to a
mechanism that repeatedly generates new copies of the same profile.

\subsection{Generational organization} \label{subsec:castle_organization}

Systematic numerical investigations reveal a remarkably simple organization of the castles across generations.
The structures can be labeled by a positive integer $r$, in the order of their emergence.

We call the generation in which castle $r$ becomes fully developed its
\emph{birth generation} and denote it by $K_r$. The observed pattern is
\begin{equation}
    K_r=62r-38,
    \qquad r\geq 1.
    \label{eq:castle_birth}
\end{equation}
Thus \eqref{eq:castle_birth} places the first three births in generations
24, 86 and 148. For $k\geq K_r$, we call $t=k-K_r$ the \emph{age} of
castle $r$. Its position in generation $k$ is given by the polynomial
\begin{equation}
    P(k,r)=62kr-53k-1922r^2+3187r-1318.
    \label{eq:castle_position}
\end{equation}
Its base level is
\begin{equation*}
    B_r=62r-54=8+62(r-1).
\end{equation*}
Equivalently, the position polynomial is
\[
 P(k,r)=\frac{K_r^2}{2}-99r-26+(B_r+1)(k-K_r),
\]
i.e., the position at birth plus velocity times age.
According to this scheme, the $r$th castle is described by the relation
\begin{equation*}
    d_k(P(k,r)+j)=B_r+c(j),
    \qquad 0\leq j\leq 48,
\end{equation*}
for every generation $k\geq K_r$. It is convenient to group the generations into successive blocks of length 62,
\begin{equation*}
    \mathcal{K}_R
    =\{k:62R-38\leq k\leq 62R+23\},
    \qquad R\geq 1.
\end{equation*}
For $k\in\mathcal{K}_R$, the scheme predicts the simultaneous presence of the castles with labels
$r=1,\ldots,R$. 

Some consequences of these relations are worth noting. 
{\sl First}, the horizontal displacement of a given castle under the transition from generation $k$ to generation
$k+1$ is constant:
\begin{equation}
    P(k+1,r)-P(k,r)=62r-53=B_r+1.
    \label{eq:castle_velocity}
\end{equation}
The castles thus propagate with different, but individually constant, velocities in the variable $m$.
Their vertical positions remain unchanged. 
{\sl Second}, successive castles have velocities differing by 62. Their mutual distance is consequently an
increasing function of the generation number.
More explicitly,
\begin{equation}
    P(k,r+1)-P(k,r)
    =2753+62(k-K_{r+1}),
    \qquad k\geq K_{r+1}.
    \label{eq:castle_separation}
\end{equation}
In particular, at the emergence of a new castle, its distance from the preceding castle is always 2753.
This distance is much larger than the width of the castle profile.
{\sl Third}, in the scaled variables $x=P(k,r)/k^2$ and $y=B_r/k$, the position formula gives
\[
 x=y-\frac{y^2}{2}+\frac{k-161r+140}{k^2}
   =y-\frac{y^2}{2}+O(k^{-1}),
\]
uniformly for $K_r\leq k$. To leading order this is the first branch of the formal continuum curve \eqref{eq:continuum-first-two-arcs}.
For large $r$, a castle is born near $(x,y)=(1/2,1)$ and for fixed $r$ approaches the origin as $k$ increases, as illustrated in Fig.~\ref{fig:first_castle_glimpse}.
The castles therefore resemble gliders in the language of cellular automata: localized patterns of constant shape and velocity. The generating region near the end of Domain~1 acts, in this analogy, like a glider gun. No equivalence to a cellular automaton is assumed.

\subsection{The Castle Theorem} \label{subsec:castle_theorem}

The relations presented in the preceding subsection were originally established by numerical exploration.
The main result of this paper is that the entire scheme can be established rigorously, conditional only on
Conjecture~\ref{conj1}.
\begin{theorem}[Castle Theorem]
\label{thm:castle}
Assume Conjecture~\ref{conj1}. Let $c(j)$, $0\leq j\leq48$,
be the castle profile specified in
Table~\ref{tab:castle_profile}.
For each integer $r\geq 1$, recall the notation introduced in the preceding subsection:
\begin{align*}
    K_r&=62r-38, \\
    B_r&=62r-54, \\
    P(k,r)&=62kr-53k-1922r^2+3187r-1318.
\end{align*}
Then, for every integer $k\geq K_r$,
\begin{equation*}
    \boxed{
    d_k(P(k,r)+j)=B_r+c(j),
    \qquad 0\leq j\leq48.
    }
\end{equation*}
\end{theorem}
The theorem establishes both the repeated formation of new castles and the indefinite persistence of
previously formed castles.

In particular, for every generation $k\in\mathcal{K}_R$, it guarantees the existence of at least $R$ distinct, 
non-overlapping occurrences of the castle profile, at the positions specified by \eqref{eq:castle_position}.

We emphasize that the theorem is an existence and persistence result, not a classification result.
It does not exclude additional occurrences of the same profile at other positions or with other base
levels. Nor does it assert that $K_r$ is the earliest generation in which an occurrence with base level
$B_r$ can be found.

Furthermore, the theorem makes no assumption concerning the global extent of Domain~1, or the existence of the
continuum limit discussed in Section~\ref{sec:initial-plateaus}. The validity of the reduced recurrence will be
established locally wherever it is needed. In particular, Conjecture~\ref{conj2} is not required.

\subsection{Proof strategy}\label{subsec:castle_proof_outline}
The proof separates indefinite persistence from the repeated formation
of new castles. A finite fixed-point identity explains how the castle
profile is copied once we control the two entries immediately to its
left in the same generation. We call these its \emph{predecessor values}.
A short pattern (the moat) maintains a growing run of entries at the base
level just before the castle. The last two entries of this run supply
the predecessor values at every age.

To study the formation of the next castle, we follow a finite interval
that starts at the last entry of the present castle and extends to its
right. We call this moving interval the \emph{right laboratory} and its
entire initial profile relative to the base level the \emph{seed}.
At every step, propagation of the castle and the entry immediately
following it supplies the first two values in the laboratory.
After 62 generations, the laboratory contains the next moat, castle and
seed, with the base level raised by 62. We call this transition a
\emph{castle-making cycle}.

\section{Proof of the Castle Theorem}\label{sec:castle_proof}
Throughout this section we assume Conjecture~\ref{conj1}.
By a \emph{computational certificate} we mean a program that checks the
conditions required by the analytical proof using finitely many exact
integer operations. The proof proceeds in three steps.
\begin{center}
\small
\begin{tabular}{p{0.33\linewidth}p{0.18\linewidth}p{0.37\linewidth}}
\hline
Statement & Induction & Input\\\hline
Moat propagation & $m$, then age $t$ & Initial moat condition\\
Right-laboratory exactness & $x$, then age $t$ & Seed, starting pair and bounds on the arguments\\
Repeated formation & Castle label $r$ & Initial configuration and its return after 62 steps\\
\end{tabular}
\end{center}
Typewriter labels such as \cert{A} refer to the corresponding blocks of
the Fortran certificate in Appendix~\ref{app:castle_certificate}.

\subsection{Moving coordinates and the castle fixed point}\label{subsec:castle_fixed_point}

Consider castle $r$ and write $p_k=P(k,r)$ and $B=B_r$. By \eqref{eq:castle_velocity}, $p_{k+1}-p_k=B+1$. Introduce the moving-coordinate profile
\[
    q_k(j)=d_k(p_k+j)-B.
\]
Wherever the single-legged recurrence is applicable,
we obtain
\begin{align*}
B+q_{k+1}(j)
&=d_k\bigl(p_{k+1}+j-1-B-q_{k+1}(j-2)\bigr)\\
&=d_k\bigl(p_k+j-q_{k+1}(j-2)\bigr)\\
&=B+q_k\bigl(j-q_{k+1}(j-2)\bigr).
\end{align*}
Canceling $B$ on both sides yields
\begin{equation}
    q_{k+1}(j)=q_k\bigl(j-q_{k+1}(j-2)\bigr).
    \label{eq:moving_castle_recursion}
\end{equation}
The parent position in \eqref{eq:moving_castle_recursion}, measured from
$p_k$ in the preceding generation, is $j-q_{k+1}(j-2)$. Both the base level and the displacement have canceled. More generally, replacing $B$ by a
base level $b$ gives the same recurrence in a frame advancing by $b+1$.
A profile satisfying the fixed-point relation with the requisite
predecessor values and local validity propagates at this velocity.

Set $c(-2)=c(-1)=0$ for the two predecessor values relative to the base
level. We call the castle together with the entry immediately following
it, $c(49)=2$, the \emph{extended castle}. Its indices are $0,\ldots,49$.
For a fixed profile, \eqref{eq:moving_castle_recursion} requires the value
at each position to agree with the value at its parent position.
Direct inspection of Table~\ref{tab:castle_profile} (also checked in \cert{C}) gives
\begin{equation}\label{eq:castle_fixed_point}
 f(j)=j-c(j-2)\in\{0,\ldots,48\},\qquad c(f(j))=c(j),\qquad 0\leq j\leq49.
\end{equation}
For $j\leq48$ the parent remains in the castle itself. For the added entry, $f(49)=42$. Thus the fixed-point relation applies also to the entry following the castle. In the next subsection we establish the predecessor values and the local applicability of the recurrence for arbitrarily large ages.

\subsection{The moat and indefinite persistence}\label{subsec:castle_persistence}

The fixed-point relation alone does not ensure the two predecessor values in the new generation.
A short pattern to the left of the castle, which we call its \emph{moat}, provides precisely this control.
The region further to the left need not be known entry by entry: it suffices to bound its values.

A \emph{word} is a finite sequence of integers. We use $\parallel$ for
concatenation and write $Z^{\parallel n}$ for $n$ copies of a word $Z$
(the empty word if $n=0$).
The nominal \emph{moat profile} is the word of length~21
\begin{equation*}
\gamma=(-4,-1,-1)^{\parallel3}\parallel(-5,-1,-1,-5,0,-1,-1,-1,0,-1,-1,4).
\end{equation*}
For an integer $\ell\geq2$, set
\[
 X_\ell=\gamma\parallel(0)^{\parallel\ell}\parallel(c(0),\ldots,c(49)),
 \qquad |X_\ell|=71+\ell.
\]
All word indices are zero-based. The extra entry $c(49)=2$, together
with $c(48)=2$, supplies the two starting values of the right laboratory
relative to the base level (Section~\ref{subsec:castle_laboratories}).

\begin{definition}[Moat condition]\label{def:moat}
Let $B\geq8$, $Y\geq B$ and $\ell\geq2$ be integers with $Y+70+\ell\leq2^k$.
The condition $\mathcal M(k{\mid} B,Y,\ell)$ consists of
\begin{align}
 d_k(Y),\ d_k(Y+1)&\in\{B-4,B-1\},\label{eq:moat_b}\\
 d_k(Y+i)&=B+X_\ell(i), &&2\leq i\leq70+\ell,\label{eq:moat_c}\\
 \max(0,B-8-(Y-1-m))&\leq d_k(m)\leq\min(B-1,m), &&0\leq m<Y.\label{eq:moat_a}
\end{align}
\end{definition}
We call the interval $0\leq m<Y$ the \emph{prefix}. Only the bounds
\eqref{eq:moat_a} are imposed there. The moat occupies positions
$Y,\ldots,Y+20$. Its first two entries need not have their nominal
values $B+\gamma(0)=B-4$ and $B+\gamma(1)=B-1$, respectively.
A run of $\ell$ entries at level $B$ separates the moat from the castle,
which starts at $Y+21+\ell$. We call this intervening block the
\emph{zero run} because its entries vanish after subtraction of $B$.

\begin{lemma}[Moat propagation]\label{lem:moat}
Assume $k\geq B+16$. If $\mathcal M(k{\mid} B,Y,\ell)$ holds, then the condition
$\mathcal M(k+1{\mid} B,Y+B,\ell+1)$ holds.
\end{lemma}
The moat thus advances by $B$ entries per generation, whereas the castle advances by $B+1$. The intervening run grows by one entry per generation. 
The first two moat entries may depend on the region to their left, but the remaining entries do not.
\begin{proof}
Put $Y'=Y+B$ and write $q(i)=d_k(Y+i)-B$, $q'(i)=d_{k+1}(Y'+i)-B$ whenever the indices are in their respective generations.
The new rightmost index satisfies $Y'+71+\ell\leq2^k+B+1\leq2^{k+1}$, since $k\geq B+16$.
We proceed in increasing order of $m=Y'+i$, starting at $m=0$.
For $m\geq2$, the values already established in the new configuration
are nonnegative and at most $B+10<k$. Thus the first argument
$a_{k+1}(m)=d_{k+1}(m-1)$ lies on the zero plateau of $d_k$
(Lemma~\ref{lem:initial-plateaus}), so $\sigma_{k+1}(m)=0$.
The second argument is
\[
 b_{k+1}(m)=m-1-d_{k+1}(m-2)=Y+i-1-q'(i-2).
\]
Whenever $0\leq b_{k+1}(m)\leq2^k$, the single-legged recurrence reads
\begin{equation}\label{eq:moat_recursion}
 q'(i)=q(i^*),\qquad i^*=i-1-q'(i-2).
\end{equation}
Here $i^*=b_{k+1}(m)-Y$ is the parent position relative to the old moat
origin. We verify the bound on $b_{k+1}(m)$ before each application of
\eqref{eq:moat_recursion}.

\medskip\noindent\textit{Prefix and first two moat entries.}
For $m=0,1$ the initial values are zero by Conjecture~\ref{conj1}; they satisfy \eqref{eq:moat_a} with $Y'$ since $Y'\geq2B$.
For $m\geq2$ and $i\leq1$, the induction bounds at $i-2$ yield
\[
 i-9\leq q'(i-2)\leq-1,\qquad i\leq i^*\leq8.
\]
Also $0\leq d_{k+1}(m-2)\leq m-2$ gives $1\leq Y+i^*\leq m-1$.
Together with $i^*\leq8$ this places the parent inside the old configuration, so \eqref{eq:moat_recursion} applies.
If $i^*<0$, the old prefix gives $i-7\leq i^*-7\leq q(i^*)\leq-1$.
If $0\leq i^*\leq8$, the value $q(i^*)$ belongs to $\{-4,-1\}$, which also satisfies $i-7\leq q(i^*)\leq-1$ for $i\leq1$.
The copied value is nonnegative before normalization and at most its old index: this follows from \eqref{eq:moat_a} in the old prefix and from $B-1<Y$ in the first nine moat entries.
It is therefore at most $m$. For $i<0$ these are exactly the new prefix bounds, and for $i=0,1$ only the case $i^*\geq0$ occurs, giving \eqref{eq:moat_b}.

\medskip\noindent\textit{Moat and growing run.}
For $i=2,3$ the parent indices are respectively $2$ or $5$, and $3$ or $6$.
Both possible parent positions are in the first nine entries of the old moat. The two alternatives in each case agree in value, giving $q'(2)=-1$ and $q'(3)=-4$.
All subsequent parents up to $i=22$ are given in Table~\ref{tab:moat_parents}; they lie within the known part of the old configuration and reproduce $X_{\ell+1}$.
For $23\leq i\leq21+\ell$, the entry two positions back is zero relative to $B$.
Hence $i^*=i-1$ belongs to the old zero run and the new entry is zero as well.
The new run consequently extends over $21\leq i\leq21+\ell$ and has length $\ell+1$.

\begin{table}[htbp]
\centering\small
\setlength{\tabcolsep}{3.5pt}
\begin{tabular}{c|rrrrrrrrrrr}
$i$&2&3&4&5&6&7&8&9&10&11&12\\\hline
$i^*$&2,5&3,6&4&8&6&7&11&9&10&15&12\\
$X_{\ell+1}(i)$&-1&-4&-1&-1&-4&-1&-1&-5&-1&-1&-5\\[3pt]
$i$&13&14&15&16&17&18&19&20&21&22&\\\hline
$i^*$&13&18&14&16&17&18&18&20&21&17&\\
$X_{\ell+1}(i)$&0&-1&-1&-1&0&-1&-1&4&0&0&
\end{tabular}
\parbox[t]{0.85\textwidth}{
\caption{\label{tab:moat_parents}The finite part of the moat propagation. Each indicated parent belongs to the known old configuration and has the displayed new value. The entries for $i=21,22$ correspond to the beginning of the zero run.}
}
\end{table}

\medskip\noindent\textit{Castle.}
For $i=22+\ell+j$, $0\leq j\leq49$, the parent is $i^*=21+\ell+f(j)$, where $f(j)=j-c(j-2)$ and $c(-2)=c(-1)=0$.
By \eqref{eq:castle_fixed_point}, it lies in the old extended castle and has value $c(j)$ relative to $B$.
This proves \eqref{eq:moat_c} for the entire new configuration. Every application of the reduced recurrence has used arguments inside the preceding generation, completing the induction on $m$.
\end{proof}

\subsection{The right laboratory}\label{subsec:castle_laboratories}
Fix $r\geq1$ and put $K=K_r$, $B=B_r$ and $k=K+t$, where $t\geq0$
is the age of castle $r$. Write $A_t=P(K+t,r)+48$ for the position of
its final entry. The right laboratory is the interval
\[
 J_t=[A_t,A_t+W_t-1]\cap\mathbb Z,\qquad 0\leq t\leq62.
\]
It moves with the castle, $A_{t+1}-A_t=B+1$. Its first two entries
are the last two entries of the extended castle. The widths $W_t$ are
specified by the array \wcert{WW}, increasing from $W_0=57$ to
$W_{62}=2810$. The final interval must contain the next moat, castle and
seed. At every earlier step the interval must contain all parent positions
needed for the recursively generated entries of the next laboratory
profile. We call this requirement \emph{closure}.

For all $k\geq K_r\geq24$, the position formula gives $P(k,r)\leq k^2/2$: at birth this holds by the explicit expression for $P(K_r,r)$, and the velocity $B_r+1=K_r-15$ is less than $K_r$.
Consequently all laboratory indices are at most $k^2/2+2857$, which is less than $2^{k-1}$ for $k\geq24$ (check at 24 and then use induction).
We also have $P(K_r,r)\geq B_r+38$ and $A_0\geq B_r+61$, directly
from the position formula. We use these bounds in
Section~\ref{subsec:castle_cycle_return} when passing to the next castle.

\subsection{Local dynamics of the right laboratory}\label{subsec:castle_lab_dynamics}
We extract the seed, a word of length 57, from the first castle at birth.
Here $K_1=24$, $B_1=8$ and $A_0=P(24,1)+48=211$.
Direct iteration of the original recurrence \cert{A,D} gives
\[
 u_0(x)=D(2^{24}+211+x)-2^{23}-8,
 \qquad 0\leq x\leq56.
\]
The direct computation checks both arguments of \eqref{eq:original-recurrence}
and guards against integer overflow \cert{A}. The first two entries of
the seed satisfy $u_0(0)=u_0(1)=2$ \cert{D}.

For arbitrary $r$, let $x=m-A_t$ denote position relative to the laboratory
origin. Starting from the same seed, we aim to construct words $u_t$
satisfying
\begin{equation}
    d_{K+t}(A_t+x)=B+u_t(x),\qquad
    0\leq x<W_t,\quad 0\leq t\leq62.
    \label{eq:right_lab_exactness}
\end{equation}
In the right laboratory, the first summand $\sigma_k(m)$ of the reduced
recurrence need not vanish. We therefore use the plateau function $H_k$
in \eqref{eq:plateau-recurrence}. For $k=K+t$, $m=A_t+x$,
$1\leq t\leq62$ and $2\leq x<W_t$, the proposed representation
\eqref{eq:right_lab_exactness} would give the recursion arguments
\[
\begin{aligned}
 a_k(m)&=B+u_t(x-1),\\
 b_k(m)&=A_t+x-1-B-u_t(x-2)\\
       &=A_{t-1}+x-u_t(x-2).
\end{aligned}
\]
The last equality uses $A_t-A_{t-1}=B+1$.

The candidate for $a_k(m)$ must lie in the plateau range
$[0,3(K+t)-8]$. A sufficient condition independent of $r$ is
$-8\leq u_t(x-1)\leq56+3t$, since it implies
\[
    0\leq B+u_t(x-1)\leq B+56+3t\leq3(K+t)-8,
\]
where the last inequality uses $B\geq8$ and $K=B+16$.
Since $K+t-1=B+15+t$, define the plateau function in moving coordinates by
\begin{equation*}
    h_t(z)=\begin{cases}
        0,&z<15+t,  \\
        1,&z=15+t,\\
        2,&z>15+t.
    \end{cases}
\end{equation*}
Then
\[
    H_{K+t}(B+z)=h_t(z),
       \qquad -8\leq z\leq56+3t.
\]
Thus the first summand in the proposed representation is
$h_t(u_t(x-1))$. The second argument, measured from the preceding
laboratory origin $A_{t-1}$, is $x-u_t(x-2)$. Closure requires this
relative parent position to lie in $[0,W_{t-1}-1]$.

Substitution into \eqref{eq:plateau-recurrence} now gives the local
recurrence for $u_t$. Starting from the seed $u_0$, we define
\begin{align}
    u_t(0)&=u_t(1)=2,\notag\\
    u_t(x)&=h_t(u_t(x-1))+
      u_{t-1}\bigl(x-u_t(x-2)\bigr),
      &&2\leq x<W_t,\quad 1\leq t\leq62.
      \label{eq:right_lab_recursion}
\end{align}
At each step of \eqref{eq:right_lab_recursion} we check both conditions \cert{E1--E2}:
\begin{align}
    -8&\leq u_t(x-1)\leq56+3t, &&\text{(input to $h_t$ in the valid range)}
       \label{eq:right_first_pointer}\\
    0&\leq x-u_t(x-2)<W_{t-1}. &&\text{(parent in the preceding laboratory)}
       \label{eq:right_second_pointer}
\end{align}

The certificate additionally establishes the full range of the words, including their final entries and the seed \cert{H1--H2}:
\begin{equation}\label{eq:right_full_range}
 -8\leq u_t(x)\leq56+3t,\qquad 0\leq x<W_t,\quad 0\leq t\leq62.
\end{equation}
The widths can now be characterized more precisely. The final width $W_{62}=2753+57$ is the smallest containing the entire next seed.
For the computed words the preceding widths are exactly the smallest ones containing all parents needed for the next step \cert{E3}:
\[
 W_{t-1}=1+\max_{2\leq x<W_t}(x-u_t(x-2)),\qquad 1\leq t\leq62.
\]
This is a characterization of the widths in terms of the computed words, not an independent recursion for computing the widths without knowing the words.

\subsection{The castle-making cycle and completion of the proof}\label{subsec:castle_cycle_return}
We prove by induction on $r$ the following two assertions at the birth of castle $r$:
\begin{align}
 &\mathcal M(K_r{\mid} B_r,P(K_r,r)-28,7),\label{eq:cycle_hyp_moat}\\
 &d_{K_r}(A_0+x)=B_r+u_0(x),\qquad 0\leq x\leq56.\label{eq:cycle_hyp_u}
\end{align}
For $r=1$, the first castle has $K_1=24$, $B_1=8$, $P(24,1)=163$,
moat origin 135 and $A_0=211$.
The first assertion is verified directly from $D$ \cert{A,B}; the second follows from the definition of $u_0$ \cert{D}.

Assume both assertions for $r$. By Lemma~\ref{lem:moat}, for all $t\geq0$,
\begin{equation}\label{eq:moat_all_ages}
 \mathcal M(K+t{\mid} B,P(K,r)-28+Bt,7+t).
\end{equation}
Indeed $K=B+16$, and the lemma preserves the required domain bounds.
The castle in this configuration starts at $P(K,r)-28+Bt+21+7+t=P(K+t,r)$.
This proves its persistence for every age, including the two starting values of the right laboratory:
\[
 d_{K+t}(A_t)=d_{K+t}(A_t+1)=B+2.
\]
Together with \eqref{eq:cycle_hyp_u}, these are the initial values required for the induction on $t$ in \eqref{eq:right_lab_exactness}.
The verified bounds \eqref{eq:right_first_pointer} and \eqref{eq:right_second_pointer} and the local verification lemma (Lemma~\ref{lem:local_verification}) justify that induction for $0\leq t\leq62$.

\begin{figure}[htbp]
\centering
\includegraphics[width=13cm]{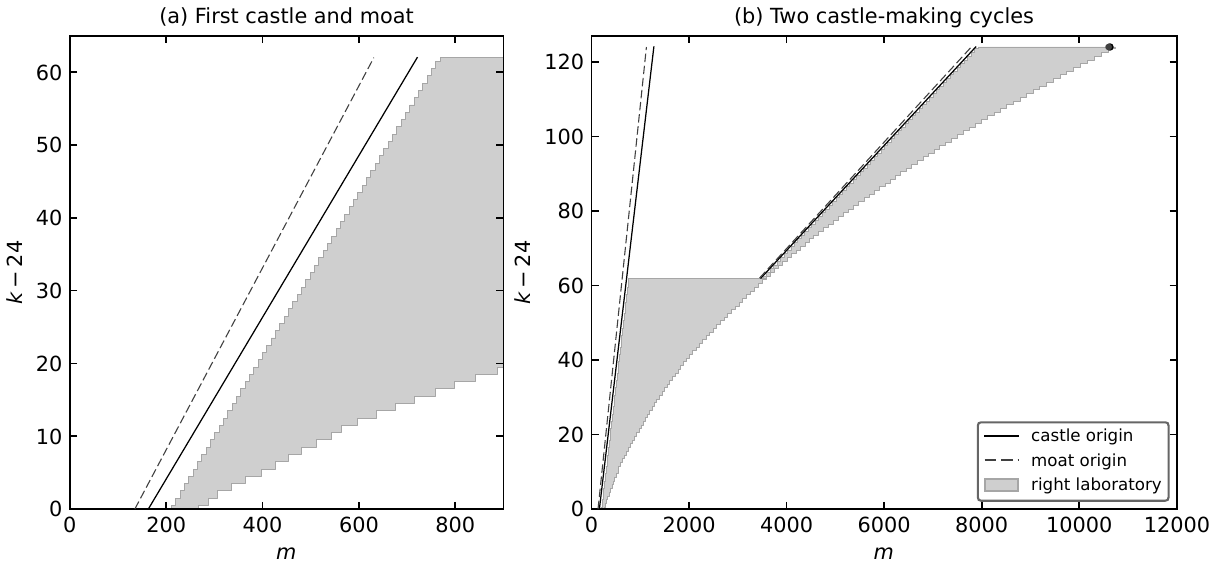}
\parbox[t]{0.85\textwidth}{\caption{\label{fig:moat_cycles}
Geometry of the first two castle-making cycles. The right laboratories (light grey) are needed only up to the birth of the next castle. Solid black and dashed lines mark the castle and moat origins; both continue to propagate after the completion of their cycles. Panel (a) enlarges the first castle and its moat (the right laboratory extends beyond the displayed range); panel (b) shows the two cycles. The increasing distance between the solid and dashed lines is the growth of the moat-to-castle separation.}}
\end{figure}

At $t=62$, the separation law \eqref{eq:castle_separation} places the next
moat, castle and right laboratory at the relative indices $2677$, $2705$
and $2753$ in the old right laboratory. Figure~\ref{fig:moat_cycles}
shows the positions of the castles, moats and laboratories during the
first two cycles. The certificate verifies \cert{F,G}
\begin{align}
 \max(-8,x-2622)&\leq u_{62}(x)\leq61, &&0\leq x<2677,\label{eq:return_prefix}\\
 u_{62}(2677),\ u_{62}(2678)&\in\{58,61\},\notag\\
 u_{62}(2677+i)&=62+X_7(i), &&2\leq i\leq77,\label{eq:return_moat}\\
 u_{62}(2753+x)&=62+u_0(x), &&0\leq x\leq56.\label{eq:return_seed}
\end{align}
Let $Y=P(K,r)-28+62B$ be the old moat origin at age 62.
The next castle has base level $B'=B+62$ and moat origin $Y'=A_{62}+2677$.
The starting pair and \eqref{eq:return_moat} establish the next moat,
zero run and extended castle. The new seed follows from \eqref{eq:return_seed}.
For $m=A_{62}+x$ with $0\leq x<2677$, \eqref{eq:return_prefix}
gives nonnegativity, the upper bound $B'-1$ and the linear part of the
lower bound in \eqref{eq:moat_a}, since
\[
 B'-8-(Y'-1-m)=B+x-2622.
\]
The upper bound by $m$ holds since $A_{62}\geq B+61$.
For $0\leq m<Y$, the old prefix bounds imply the new ones. The upper
bound cannot decrease, while the linear part of the lower bound changes
by $62-(Y'-Y)<0$. Indeed, $A_{62}=Y+21+69+48=Y+138$ and $Y'-Y=2815$.
For $Y\leq m<A_{62}$, the old configuration has values in $[B-5,B+10]$,
whereas the new linear lower bound is at most $B-2623$ there.
Also $Y\geq B+10$ by the position bound at birth, so these values are
nonnegative and at most $\min(B'-1,m)$.
Thus the new prefix bound holds everywhere to the left of $Y'$. The new moat and extended castle lie in the old right laboratory, and $Y'\geq B'$ follows from $A_{62}\geq B+61$.
This establishes \eqref{eq:cycle_hyp_moat} and \eqref{eq:cycle_hyp_u} for $r+1$.

Induction on $r$ establishes both assertions at every birth, and \eqref{eq:moat_all_ages} establishes persistence for all ages. This proves Theorem~\ref{thm:castle}.\hfill$\square$

The computational certificate verifies the initial moat condition and seed, as well as the bounds, closure and return of the right-laboratory dynamics. Moat propagation is proved analytically, and its finite table can be checked directly.

\FloatBarrier
\section{Consequences for Domain 1}\label{sec:domain1_results}
Throughout this section we continue to assume Conjecture~\ref{conj1}. The proof of the Castle Theorem gives enough information to determine the right boundary of Domain~1 and to establish the continuum limit of its first arc.

\subsection{Exact location of the domain boundary}\label{subsec:domain1_boundary}
\begin{corollary}[End of Domain 1]\label{cor:domain1_boundary}
For $0\leq t\leq61$, let
\[
 \xi_t=\min\{x:0\leq x<W_t-1,\ u_t(x)\geq15+t\}.
\]
For every $r\geq1$ and $k=K_r+t$, the end of Domain~1 is
\begin{equation}\label{eq:L_exact}
 L_k=P(k,r)+48+\xi_t.
\end{equation}
In particular, for all $k\geq24$,
\begin{equation}\label{eq:L_shift}
 L_{k+62}=L_k+62k+1823,\qquad
 L_k=\frac{k^2}{2}-\frac{99}{62}k+\rho_{k\bmod62},
\end{equation}
where $\rho$ is a bounded function of the residue class modulo 62.
\end{corollary}
\begin{proof}
Write $Y=P(K_r,r)-28+B_r t$ for the moat origin at age $t$.
By \eqref{eq:moat_all_ages}, every entry strictly to the left of $A_t$
is nonnegative and at most $B_r+10<k-1$.
By Lemma~\ref{lem:initial-plateaus}, the zero plateau of $d_{k-1}$
ends at index $k-2$. The first argument $a_k(m)=d_k(m-1)$ must
therefore reach or exceed $k-1$ for $\sigma_k(m)$ to be positive.
The laboratory words are exact by \eqref{eq:right_lab_exactness}.
For $0\leq t\leq61$, the threshold $k-1=B_r+15+t$ is reached or
exceeded before the last entry of the laboratory word \cert{H3}. By \eqref{eq:right_full_range},
the corresponding values of $d_k$ lie in the plateau range $[0,3k-8]$.
Thus the first entry of $d_k$ at or above the threshold is at
$A_t+\xi_t$, and the first positive $\sigma_k(m)$ occurs one position
later, at $m=A_t+\xi_t+1$.

The reduced recurrence is locally valid up to and including this crossing.
The preceding entries $d_k(m-1)$ and $d_k(m-2)$ are nonnegative and
at most their respective indices. For the prefix this follows from \eqref{eq:moat_a}. For the moat,
zero run and castle use $Y\geq B_r+10$, and for the right laboratory use
$A_t\geq B_r+56+3t$, which follows from the birth bound and velocity.
Consequently $1\leq b_k(m)\leq m-1$. The quadratic index bound in
Section~\ref{subsec:castle_laboratories} is less than $2^{k-1}$.
These arguments apply also at $t=0$. The definition of $L_k$ now gives
\eqref{eq:L_exact}.
Since $\xi_t$ is independent of $r$, the position polynomial gives
\[
 L_{k+62}-L_k=P(k+62,r+1)-P(k,r)=62k+1823.
\]
Subtracting the change of $k^2/2-99k/62$ yields the periodic remainder in \eqref{eq:L_shift}.
\end{proof}
For example, at $k=24$ the seed gives $\xi_0=39$, hence
$L_{24}=211+39=250$. Here $a_{24}(250)=22$ and $a_{24}(251)=26$,
so the first argument jumps across the threshold 23. The first summand
changes from $\sigma_{24}(250)=0$ to $\sigma_{24}(251)=2$.

The 62-generation cycle thus determines the boundary of Domain~1 exactly,
including its linear correction to quadratic growth. In particular
$L_k/k^2\to1/2$.

\subsection{Bounds between successive castles}\label{subsec:intercastle_bounds}
\begin{lemma}[Lower bound between castles]\label{lem:intercastle}
For every $r\geq1$ and $k\geq K_{r+1}$,
\[
 d_k(m)\geq B_r-8,\qquad P(k,r)\leq m\leq P(k,r+1)+49.
\]
\end{lemma}
\begin{proof}
Write $B=B_r$, $p=P(k,r)$ and $p_+=P(k,r+1)$. At $k=K_{r+1}$ the interval is covered by castle $r$ and the right laboratory of its completed cycle. The castle profile and \eqref{eq:right_full_range} give the required lower bound.
Assume the assertion at $k$. In generation $k+1$, the old castle and the moat, zero run and extended castle of $r+1$ satisfy the bound directly by \eqref{eq:moat_all_ages}. Let $Y$ and $Y'=Y+B+62$ be the moat origins of castle $r+1$ at $k$ and $k+1$ respectively.
It remains to consider $P(k+1,r)+50\leq m<Y'$, if nonempty, in increasing order of $m$. The prefix condition of castle $r+1$ bounds the preceding entries by $B+61<k$ and ensures nonnegativity. The induction on $m$ gives $d_{k+1}(m-2)\geq B-8$, starting with the last two entries of the extended castle $r$.
The second argument $b=b_{k+1}(m)=m-1-d_{k+1}(m-2)$ consequently satisfies
\[
 p-11\leq b\leq Y+68\leq p_++49,
\]
where the upper bound uses the moat-to-castle distance $21+\ell\geq28$.
If $b\geq p$, the induction on $k$ applies. Otherwise $b$ belongs to the old zero run of castle $r$, which has length at least $7+62=69$, and $d_k(b)=B$.
In either case $b$ is a valid parent position in generation $k$.
The prefix bound gives $0\leq a_{k+1}(m)=d_{k+1}(m-1)\leq B+61<k$,
so $\sigma_{k+1}(m)=0$ by Lemma~\ref{lem:initial-plateaus}.
The single-legged recurrence now gives $d_{k+1}(m)=d_k(b)\geq B-8$.
This closes both inductions.
\end{proof}

\subsection{The continuum limit of the first arc}\label{subsec:continuum_rigorous}
\begin{corollary}[First-arc continuum limit]\label{cor:first_arc}
There is a constant $C$ independent of $k,m$ such that, for all $k\geq24$ and $0\leq m\leq L_k$,
\begin{equation}\label{eq:implicit_scaling}
 \left|\frac{m}{k^2}-\left(y-\frac{y^2}{2}\right)\right|\leq\frac{C}{k},
 \qquad y=\frac{d_k(m)}{k}.
\end{equation}
In particular, along any sequence of indices $0\leq m\leq L_k$ with $m/k^2\to x$ as $k\to\infty$,
\[
 x\in[0,1/2],\qquad \frac{d_k(m)}{k}\longrightarrow 1-\sqrt{1-2x}.
\]
\end{corollary}
\begin{proof}
Put $G_k(d)=kd-d^2/2$. The position formula gives the exact identity
\[
 P(k,r)=G_k(B_r)+k-161r+140.
\]
Since $r=O(k)$ for every castle with $K_r\leq k$, the difference is uniformly $O(k)$.
Let $R$ be the label of the most recently formed castle in generation $k$, and for $m\geq P(k,1)$ let $r$ be the largest label in $\{1,\ldots,R\}$ with $P(k,r)\leq m$.
If $r<R$, Lemma~\ref{lem:intercastle} and the moat condition for $r+1$ give
\[
 B_r-8\leq d_k(m)\leq B_{r+1}+4=B_r+66.
\]
Indeed $m<P(k,r+1)$, so it lies in the prefix, moat or zero run of the next castle. The two successive castle positions differ by $O(k)$ uniformly by \eqref{eq:castle_separation}.
It follows that $m=G_k(B_r)+O(k)$ and $d_k(m)=B_r+O(1)$.
If $r=R$, $m$ lies in the last castle or in its right laboratory up to $L_k$. The profile and \eqref{eq:right_full_range}, with $0\leq k-K_R\leq61$, again give $d_k(m)=B_R+O(1)$. Here $m-P(k,R)$ is bounded by $48+2810$.
The derivative of $G_k$ is $O(k)$ on the relevant range $[0,k+O(1)]$, so in both cases $m=G_k(d_k(m))+O(k)$ uniformly.
Finally, if $m<P(k,1)=9k-53$, the first castle's moat condition bounds $d_k(m)$ between 0 and 12, and the same estimate holds.
Dividing by $k^2$ proves \eqref{eq:implicit_scaling}.
Nonnegativity and the threshold definition give $0\leq y\leq1+O(k^{-1})$ (at $m=L_k$ use the full range of the right laboratory). The boundary asymptotics imply $x\in[0,1/2]$. Every accumulation point of $y$ therefore belongs to $[0,1]$ and solves $x=y-y^2/2$, whose unique solution there is $1-\sqrt{1-2x}$.
\end{proof}

The error in \eqref{eq:implicit_scaling} is uniform. For $x=m/k^2\leq1/2$ it implies
\[
 \big|(1-y)^2-(1-2x)\big|\leq2C/k.
\]
Since $y\leq1+O(k^{-1})$, taking square roots gives an $O(k^{-1/2})$ error for $y$ relative to the first branch, uniformly up to the endpoint. On any fixed compact subinterval of $[0,1/2)$, the sum $|1-y|+\sqrt{1-2x}$ is bounded away from zero, improving the error to $O(k^{-1})$.
Thus the first branch of the formal approximation \eqref{eq:continuum-first-two-arcs} is rigorously established by discrete structural bounds, rather than by a smoothness assumption. The second branch and the transition beyond Domain~1 remain outside the scope of the proof.

\newpage

\section{Discussion and outlook}\label{sec:discussion}

A remarkable feature of the dynamics studied here is the influence of the initial plateaus, whose lengths grow linearly with $k$, on a region
whose extent grows quadratically with $k$. This is possible because the first recursion argument is itself a value of the reduced sequence.
As long as this value remains sufficiently small, the first summand is determined by the explicitly known plateau function $H_k$.

The resulting simplification of the recurrence may help explain the emergence of regular structures in an otherwise highly irregular sequence.
In \eqref{eq:plateau-recurrence}, one of the two preceding entries determines an additive correction, while the other determines the position
from which a value is copied. In Domain~1 the correction vanishes altogether. A further simplification occurs in moving coordinates, where
the dependence on the individual castle's base level disappears from the local dynamics. This property is essential to the possibility of
establishing an infinite sequence of castle births by a finite computational verification combined with induction.

Recurrences of the form \eqref{eq:plateau-recurrence}, with prescribed step functions, may deserve investigation in their own right. How
sensitive is the emergence of propagating patterns to the choice of these functions? In particular, can the remarkable period of 62 generations be
understood from a more elementary property of the dynamics?

A further open problem concerns the continuum limit beyond the first arc. The numerical observations suggest that the scaling behavior extends
considerably further into the small-$d$ regime. Establishing the second branch of \eqref{eq:continuum-first-two-arcs} rigorously would be a
natural next step towards understanding the larger-scale organization of this region.

\newpage

\lstdefinestyle{castlefortran}{
  language={[90]Fortran},
  basicstyle=\fontfamily{lmtt}\fontseries{l}
             \fontsize{9.2}{10.8}\selectfont,
  keywordstyle=\fontseries{b}\selectfont,
  morekeywords={enddo,endif,error,stop,include},
  commentstyle=\upshape\color{black!70},
  showstringspaces=false,
  columns=fullflexible,
  upquote=true,
  keepspaces=true,
  frame=single,
  breaklines=true,
  numbers=left,
  numberstyle=\tiny\color{black!55},
  xleftmargin=1.5em,
  framexleftmargin=1.5em
}

\appendix
\section{Fortran code listings} \label{sec:appendix}

\subsection{Fortran Program: Verification of Conjecture 1 for \texorpdfstring{$k \leq 31$}{k ≤ 31}} \label{lst:fortran-conj1}
\begin{lstlisting}[style=castlefortran]
      program conjecture1 ; use iso_fortran_env, only: int32, int64 ; implicit none

      integer(int32), parameter   :: kmax = 31
      integer(int64)              :: nmax,n
      integer(int64)              :: k,n1,n2
      integer(int32), allocatable :: D(:)

      nmax = 2_int64**kmax + 1_int64 ; allocate(D(nmax))

      D(1) = 1 ; D(2) = 1

      do n = 3, nmax
        n1 = D(n-1)
        n2 = n - 1_int64 - D(n-2)
        if(n1 < 1 .or. n1 > n-1)     error stop 'n1'
        if(n2 < 1 .or. n2 > n-1)     error stop 'n2'
        if(D(n1) > huge(D(1))-D(n2)) error stop 'overflow'
        D(n) = D(n1) + D(n2)
      enddo

      do k = 2, kmax
        if( D(2_int64**k)   /= 2_int64**(k-1) ) error stop 'd1'
        if( D(2_int64**k+1) /= 2_int64**(k-1) ) error stop 'd2'
      enddo

      write(*,*) "All checks passed!"

      deallocate(d)
      end program conjecture1
\end{lstlisting}
\clearpage

\subsection{Fortran Program: Verification of Conjecture 2 for \texorpdfstring{$k \leq 30$}{k ≤ 30}} \label{lst:fortran-conj2}
\begin{lstlisting}[style=castlefortran]
      program conjecture2 ; use iso_fortran_env, only: int32, int64 ; implicit none

      integer(int32), parameter   :: kmax = 31
      integer(int64)              :: nmax,n,k
      integer(int64)              :: n1,n2,nu,no

      integer(int32), allocatable :: D(:)

      nmax = 2_int64**kmax+1_int64 ; allocate(D(nmax))

      D(1) = 1 ; D(2) = 1

      do n = 3, nmax
        n1 = D(n-1)
        n2 = n - 1_int64 - D(n-2)
        if(n1 < 1 .or. n1 > n-1)     error stop 'n1'
        if(n2 < 1 .or. n2 > n-1)     error stop 'n2'
        if(D(n1) > huge(D(1))-D(n2)) error stop 'overflow'
        D(n) = D(n1) + D(n2)
      enddo

      do k = 2, kmax-1
        nu= 2_int64**k+1
        no= 2_int64**(k+1)
        do n= nu,no
          n1= D(n-1)
          n2= n-1-D(n-2)
          if(n1 < 2_int64**(k-1)) error stop "n1 l"
          if(n1 > 2_int64**k    ) error stop "n1 r"
          if(n2 < 2_int64**(k-1)) error stop "n2 l"
          if(n2 > 2_int64**k)     error stop "n2 r"
        enddo
      enddo

      write(*,*) "All checks passed!"

      deallocate(d)
      end program conjecture2
\end{lstlisting}
\clearpage

\newpage
\subsection{Fortran Program: Rolling recurrence for \texorpdfstring{$d_k$}{d\_k}} \label{lst:rolling}
\begin{lstlisting}[style=castlefortran]
program rolling_recurrence ; use iso_fortran_env, only: int64 ; implicit none

  integer, parameter :: kmax = 1000, lmax = 10**7
  integer            :: k,m,limit,old_limit,old,new
  integer(int64)     :: a,b
  integer(int64), allocatable :: d(:,:)

  allocate(d(0:lmax,2))
  old=1 ; new=2 ; old_limit=2
  d(0:2,old) = [0_int64,1_int64,1_int64]

  do k=2,kmax
    limit = old_limit + min(old_limit,lmax-old_limit)
    d(0:1,new) = 0
    do m=2,limit
      a = d(m-1,new)
      b = m-1_int64-d(m-2,new)
      if(a < 0 .or. a > old_limit)    error stop 'a'
      if(b < 0 .or. b > old_limit)    error stop 'b'
      if(d(a,old) > huge(a)-d(b,old)) error stop 'overflow'
      d(m,new) = d(a,old)+d(b,old)
    enddo
    ! The computed segment is d(0:limit,new).
    old=new ; new=3-old ; old_limit=limit
  enddo
  write(*,*) 'All checks passed!'
end program rolling_recurrence
\end{lstlisting}
\clearpage
\subsection{Fortran program: Computational certificate} \label{app:castle_certificate}
\subsubsection{Main program}
\noindent\texttt{\detokenize{certificate_moat.f90}}\par\smallskip
\begin{lstlisting}[style=castlefortran]
! Finite certificate for the Castle Theorem and the Domain 1 corollaries.

program certificate_moat

implicit none

integer, parameter :: c(0:49) = [ &
  0,0,0,0,6,-1,0,6,6,0,   &
  6,0,0,8,6,6,6,0,0,0,    &
  6,10,6,8,0,0,7,10,10,0, &
  6,0,7,4,10,0,7,7,0,7,   &
  2,10,2,4,2,10,2,7,2,2 ]
  
integer, parameter :: gamma(0:20) = [ &
  -4,-1,-1,-4,-1,-1,-4,-1,-1,         &
  -5,-1,-1,-5,0,-1,-1,-1,0,-1,-1,4  ]
  
integer, parameter :: WW(0:62) = [ &
  57,68,79,99,118,142,163,180,198,220,244,254,279,309,340,371,     &
  404,435,471,507,542,577,611,648,681,722,754,790,829,868,917,963, &
  1004,1042,1089,1134,1182,1232,1277,1326,1380,1436,1492,1549,     &
  1608,1669,1730,1792,1857,1921,1983,2048,2117,2183,2250,2320,     &
  2388,2455,2526,2602,2668,2739,2810 ]
  
integer, allocatable :: D(:)
integer :: u(0:62,0:2809), X7(0:77), ext(-2:49)
integer :: n,n1,n2,m,i,j,f,t,x,a,b,z

include 'certificate_moat_seed.inc'   ! A-D: initial conditions and fixed point
include 'certificate_moat_cycle.inc'  ! E-H: right laboratory and return

write(*,*) 'All checks passed!'

end program certificate_moat
\end{lstlisting}
\clearpage
\subsubsection{Initial conditions and fixed point: A--D}
\noindent\texttt{\detokenize{certificate_moat_seed.inc}}\par\smallskip
\begin{lstlisting}[style=castlefortran]
! A: Direct iteration of D; check arguments and integer overflow.
allocate(D(1:2**24+267))
D(1)=1; D(2)=1
do n=3,size(D)
  n1=D(n-1); n2=n-1-D(n-2)
  if (n1 < 1 .or. n1 > n-1)     error stop 'A1'
  if (n2 < 1 .or. n2 > n-1)     error stop 'A2'
  if (D(n1) > huge(D(1))-D(n2)) error stop 'A3'
  D(n)=D(n1)+D(n2)
enddo

! B: Moat condition M(24 | 8,135,7).
X7(0:20)=gamma; X7(21:27)=0; X7(28:77)=c
do m=0,134
  z=D(2**24+m)-2**23
  if (z < max(0,m-134) .or. z > min(7,m)) error stop 'B1'
enddo
do i=0,77
  z=D(2**24+135+i)-2**23-8
  if (i < 2 .and. z /= -4 .and. z /= -1)  error stop 'B2'
  if (i >= 2 .and. z /= X7(i))            error stop 'B3'
enddo

! C: Fixed point including the entry immediately following the castle.
ext(-2:-1)=0; ext(0:49)=c
do j=0,49
  f=j-ext(j-2)
  if (f < 0 .or. f > 48) error stop 'C1'
  if (c(f) /= c(j))      error stop 'C2'
enddo

! D: Extract the normalized right-laboratory seed.
do x=0,56
  u(0,x)=D(2**24+211+x)-2**23-8
enddo
if (any(u(0,0:1) /= 2)) error stop 'D'
deallocate(D)
\end{lstlisting}
\clearpage
\subsubsection{Right-laboratory dynamics and return: E--H}
\noindent\texttt{\detokenize{certificate_moat_cycle.inc}}\par\smallskip
\begin{lstlisting}[style=castlefortran]
! E: Right-laboratory recurrence; verify closure before every lookup.
do t=1,62
  u(t,0:1)=2
  do x=2,WW(t)-1
    a=u(t,x-1); b=x-u(t,x-2)
    if (a < -8 .or. a > 56+3*t)  error stop 'E1'
    if (b < 0 .or. b >= WW(t-1)) error stop 'E2'
    u(t,x)=u(t-1,b)
    if (a == 15+t) u(t,x)=u(t,x)+1
    if (a > 15+t)  u(t,x)=u(t,x)+2
  enddo
  ! The preceding width is minimal for these computed words.
  if (WW(t-1) /= 1+maxval([(x-u(t,x-2),x=2,WW(t)-1)])) error stop 'E3'
enddo

! F: Return of the right seed, shifted up by 62.
if (any(u(62,2753:2809) /= u(0,0:56)+62)) error stop 'F'

! G: Return of the moat condition for the next castle.
do x=0,2676
  if (u(62,x) > 61)             error stop 'G1'
  if (u(62,x) < max(-8,x-2622)) error stop 'G2'
enddo
do i=0,77
  z=u(62,2677+i)-62
  if (i < 2 .and. z /= -4 .and. z /= -1) error stop 'G3'
  if (i >= 2 .and. z /= X7(i))           error stop 'G4'
enddo

! H: Full range (including seed and final entries) and first crossing.
do t=0,62
  if (minval(u(t,0:WW(t)-1)) < -8)     error stop 'H1'
  if (maxval(u(t,0:WW(t)-1)) > 56+3*t) error stop 'H2'
enddo
do t=0,61
  if (all(u(t,0:WW(t)-2) < 15+t))      error stop 'H3'
enddo
\end{lstlisting}
\clearpage

\section*{AI disclosure}
\addcontentsline{toc}{section}{AI disclosure}
Several years before using generative AI in this research, the author discovered and investigated the castle patterns in the semi-tame region.
Through numerical computation and detailed manual analysis, he traced their genealogy and established their empirical kinematics.
In the course of these earlier investigations, he also derived the reduced recurrence, developed the rolling algorithm, proved the results
on the initial plateaus, and studied the single-legged recurrence and the fixed-point property of the castle profile.
The results now stated in the Castle Theorem were already conjectured at that stage.

For the present work, generative AI tools (initially Gemini and subsequently predominantly ChatGPT) were used extensively in mathematical
exploration and in the development and critical examination of proof strategies.
A first complete proof of the Castle Theorem, conditional on the dyadic conjecture, emerged from an extended interaction between the author
and ChatGPT. A subsequent review of this proof using Claude suggested the moat mechanism, leading to a substantial simplification of the proof, as well
as two additional results concerning Domain~1, namely the exact characterization of its right boundary and the first-arc continuum limit.
Generative AI tools were also used in the development and checking of computer programs, the preparation of figures, and the drafting and
revision of the manuscript.

The author takes full responsibility for the mathematical arguments, the computational certificate, and the final text.

\newpage
\begingroup
\linespread{0.98}\selectfont

\endgroup

\end{document}